\documentclass[12pt]{article}

\usepackage{amssymb}
\usepackage{amsmath}
\usepackage[hiresbb]{graphicx}
\usepackage{subcaption}
\usepackage{amsthm}   
\usepackage{authblk}   
\usepackage{lscape}   
\usepackage{url}
\usepackage{multirow}

\usepackage{setspace}

\usepackage{natbib}
\usepackage{times}

\makeatletter
\def\mojiparline#1{
    \newcounter{mpl}
    \setcounter{mpl}{#1}
    \@tempdima=\linewidth
    \advance\@tempdima by-\value{mpl}zw
    \addtocounter{mpl}{-1}
    \divide\@tempdima by \value{mpl}
    \advance\kanjiskip by\@tempdima
    \advance\parindent by\@tempdima
}
\makeatother
\def\linesparpage#1{
    \baselineskip=\textheight
    \divide\baselineskip by #1
}

\allowdisplaybreaks[4]

\usepackage[top=1in,bottom=1in,left=1in,right=1in]{geometry}

\title{ {\bf Averaging Conditional Treatment Effects within Strata via Bayesian Partial Pooling of Covariate Distributions} }

\author[1]{Tomohiro Ohigashi}
\author[2]{Shonosuke Sugasawa}

\affil[1]{Department of Information and Computer Technology, Faculty of Engineering, Tokyo University of Science, Tokyo, Japan}
\affil[2]{Faculty of Economics, Keio University, Tokyo, Japan}

\begin{document}
\linesparpage{25}
\allowdisplaybreaks[4]
\begin{singlespace}
\maketitle
\end{singlespace}

\vspace{-0.5cm}
\begin{center}
{\large\bf Abstract}
\end{center}
Estimating stratum-specific average treatment effects through standardization involves averaging conditional treatment effects over the corresponding covariate distributions. In strata with few observations, empirical and Bayesian bootstrap estimates of these distributions can be imprecise, whereas indiscriminate pooling across strata may mask distributional heterogeneity. To address this difficulty, we propose a Bayesian latent cluster mixture (LCM) model for partial pooling of covariate distributions across strata by sharing mixture components while allowing each stratum to have its own mixing proportions. This representation permits information borrowing while accommodating differences among strata. The covariate distribution model can be fitted separately from the outcome regression, and posterior uncertainty from both is incorporated into standardization. We compare LCM with the empirical distribution, Bayesian bootstrap, and hierarchical Bayesian bootstrap in simulations with a known treatment effect function and with estimated outcome regressions, including Bayesian additive regression trees. LCM often reduces root mean squared error in sparsely populated strata, although gains depend on the underlying distributional structure and nominal credible interval coverage is not consistently attained. An application to right heart catheterization data illustrates cross-stratum information sharing in an observational study with 15 unequally sized strata, although LCM does not uniformly produce narrower credible intervals. These findings suggest that LCM is a complementary approach for estimating stratum-specific covariate distributions, while highlighting the context-dependent benefits of information borrowing.


\section{Introduction}

The estimation of the average treatment effect (ATE) is a central objective in causal inference. 
However, treatment effects may vary across subpopulations, and the overall ATE may hide important differences in treatment benefits or harms \citep{rothwellSubgroupAnalysisRandomised2005,kentPersonalizedEvidenceBased2018}. 
This motivates the estimation of stratum-specific ATEs, which quantify average causal effects within subpopulations defined by characteristics such as age, disease type, or biomarker status \citep{wangStatisticsMedicineReporting2007,wangAccountingUncertaintyConfounder2015}. 
Such estimates can provide valuable information for treatment decisions and targeted interventions. 
However, in practice, the sample sizes of these strata may vary considerably, and the reliable estimation of stratum-specific ATEs can be challenging when some strata contain only a small number of individuals \citep{xieEstimatingHeterogeneousTreatment2012}.

One common approach to estimating stratum-specific ATEs is standardization, a special case of the g-formula \citep{robinsNewApproachCausal1986,wangAccountingUncertaintyConfounder2015}.
For each stratum, this approach averages conditional treatment effects over the corresponding covariate distribution.
Consequently, standardization requires the estimation of both the outcome regression function and the covariate distribution within each stratum. 
When treatment effects vary with covariates, differences in the covariate distributions across strata can lead to differences in stratum-specific ATEs. 
Therefore, inaccurate estimation of these distributions can affect the resulting ATE estimates, particularly in sparsely populated strata where the available covariate information is limited.

A common approach to standardization is to approximate the covariate distribution within each stratum using its empirical distribution. 
This approach averages the predicted treatment-specific outcomes over the observed covariate values within the target stratum, without requiring parametric assumptions about the covariate distribution. 
However, when combined with Bayesian outcome regression models, treating the empirical distribution as fixed does not account for uncertainty in the covariate distribution when constructing the posterior distribution of the stratum-specific ATE \citep{oganisianPracticalIntroductionBayesian2021,liBayesianCausalInference2023}. 
To incorporate this source of uncertainty, Rubin's Bayesian bootstrap (BB) can be used to assign random weights to the observed covariate values \citep{rubin1981bayesian,wangAccountingUncertaintyConfounder2015}. 
Nevertheless, both the empirical distribution and the BB restrict the support of the estimated covariate distribution to values observed within the target stratum. 
When applied separately to each stratum, neither approach allows information about the covariate distribution to be borrowed from other strata. 
This limitation can be particularly problematic in sparsely populated strata, where the observed covariate values may not adequately represent the underlying distribution.

To address the lack of information sharing across strata, \citet{oganisianHierarchicalBayesianBootstrap2024} proposed the hierarchical Bayesian bootstrap (HBB), which enables partial pooling of stratum-specific covariate distributions through a hierarchical Dirichlet process. 
By shrinking these distributions toward a common distribution estimated from the pooled sample, the HBB allows sparsely populated strata to borrow covariate information from other strata while retaining stratum-specific probability weights. 
However, the degree of information borrowing is primarily determined by the stratum sample size and a concentration parameter, rather than by the similarity of covariate distributions across strata. 
Consequently, when covariate distributions differ substantially across strata, borrowing information from the overall distribution may introduce bias. 
Similar to BB, HBB assigns probability mass only to observed covariate vectors, although its support extends to observations from other strata.
These limitations motivate a more flexible approach that allows information sharing across strata while accommodating heterogeneity in their covariate distributions.

To address these limitations, we propose a latent cluster mixture (LCM) model for Bayesian partial pooling of covariate distributions across strata, building on latent mixture modeling for clustered data \citep{sugasawa2019latent,sugasawa2021grouped}.
The model shares mixture components across strata while allowing the mixing proportions to vary by stratum.
Furthermore, Gaussian kernels allow the proposed approach to assign positive density to continuous covariate values not observed in the sample, unlike the empirical distribution, BB, and HBB.
We incorporate posterior draws of the LCM-based covariate distributions into standardization, allowing uncertainty in both the covariate distributions and the outcome regression model to be propagated into the posterior distributions of stratum-specific ATEs. 
Since the covariate distribution and outcome regression models can be fitted separately, the proposed approach can average posterior draws of conditional treatment effects from arbitrary Bayesian methods such as Bayesian additive regression trees \citep{chipman2010bart,hill2011bayesian} or Bayesian causal forests \citep{hahn2020bayesian}.

The remainder of this paper is organized as follows.
In Section \ref{sec:preliminaries}, we introduce the causal estimand of interest and review standardization for estimating stratum-specific ATEs.
In Section \ref{sec:method}, we develop the proposed latent cluster mixture model for stratum-specific covariate distributions and describe posterior computation and its application to stratum-specific ATE estimation.
In Section \ref{sec:simulation}, we present simulation studies to evaluate the performance of the proposed method.
In Section \ref{sec:application}, we illustrate the proposed method using a real data application.
We conclude our paper in Section \ref{sec:discussion} with further discussion.

\section{Preliminary\label{sec:preliminaries}}

Suppose that we observe independent data $\mathcal{D}=\{(Y_i,A_i,X_i)\}_{i=1}^n$, where $Y_i$ denotes the outcome, $A_i\in\{0,1\}$ is a binary treatment indicator, and $X_i$ is a vector of pretreatment covariates.
Let $Y_{ai}$ denote the potential outcome for individual $i$ under treatment $a\in\{0,1\}$.
The population average treatment effect (PATE) is defined as $\tau=\mathbb{E}[Y_{1i}-Y_{0i}]$.
To characterize treatment effect heterogeneity, the conditional average treatment effect (CATE) is defined as $\tau(x) = \mathbb{E}[Y_{1i}-Y_{0i}\mid X_i=x]$.
In this study, we focus on the average treatment effect within subpopulations defined by selected pretreatment covariates.
Let $V$ denote a categorical variable constructed from selected pretreatment covariates, defining $K$ prespecified strata.
For $v=1,\ldots,K$, the stratum-specific ATE is defined as
\begin{equation}
\tau(v) = \mathbb{E}[Y_{1i}-Y_{0i}\mid V_i=v]. \label{eq:estimand}
\end{equation}
By the law of iterated expectations, $\tau(v)=\mathbb{E}[\tau(X_i)\mid V_i=v]$.
Thus, the stratum-specific ATE is obtained by averaging conditional treatment effects within stratum $v$.

To identify these causal effects from observed data, we assume the stable unit treatment value assumption (SUTVA), which requires consistency and no interference between individuals \citep{oganisianPracticalIntroductionBayesian2021}.
We also assume strong ignorability of the treatment assignment, consisting of conditional exchangeability, $(Y_{1i},Y_{0i})\perp\!\!\!\perp A_i\mid X_i$, and positivity, $0<\Pr(A_i=1\mid X_i=x)<1$, for covariate values in the target population \citep{rosenbaumCentralRolePropensity1983}.
Under these assumptions, the CATE is identified as $\tau(x) = m(1,x)-m(0,x)$, where $m(a,x) = \mathbb{E}[Y\mid A=a,X=x]$ denotes the outcome regression function.

Let $X=(V,W)$ denote the partition of the pretreatment covariates, where $V$ defines the strata of interest and $W$ consists of the remaining covariates.
By marginalizing over $W$, the stratum-specific ATE can be identified through standardization as
\[
\tau(v) = \int \left\{ m(1,v,w)-m(0,v,w) \right\} \,dP_v(w),
\]
where $m(a,v,w) = \mathbb{E}[Y\mid A=a,V=v,W=w]$ denotes the outcome regression function and $P_v$ denotes the conditional distribution of $W$ given $V=v$.
Therefore, estimating $\tau(v)$ requires estimation of both the outcome regression function and the stratum-specific covariate distribution.

\section{Latent Cluster Mixture Approach to Stratum-Specific ATE Estimation}
\label{sec:method}

\subsection{Latent Cluster Mixture Model}
\label{subsec:lcm}

We propose the LCM model for estimating the stratum-specific covariate distributions $P_v$, building on latent mixture modeling for clustered data \citep{sugasawa2019latent,sugasawa2021grouped}.
Let $\mathcal{S}_v=\{i:V_i=v\}$ denote the set of individuals in stratum $v$, and let $n_v=|\mathcal{S}_v|$ be the corresponding sample size, for $v=1,\ldots,K$.
We model the conditional distribution of $W$ given $V=v$ using the following finite mixture:
\begin{equation}
f_v(w) = \sum_{\ell=1}^{L} \pi_{v\ell}h_\ell(w), \quad v=1,\ldots,K, \label{eq:LCM}
\end{equation}
where $h_\ell(w)$ denotes the $\ell$th mixture component shared across all strata, $\pi_{v\ell}$ is the stratum-specific mixing proportion satisfying $\pi_{v\ell}\geq 0$ and
$\sum_{\ell=1}^{L}\pi_{v\ell}=1$, and $L$ is the number of mixture components.
We set $L$ to a sufficiently large value to accommodate heterogeneous covariate distributions across strata.

Suppose that $W=(W_1,\ldots,W_p)$ contains continuous and/or categorical covariates.
We assume conditional independence among covariates within each mixture component, so that
\[
h_\ell(w) = \prod_{k=1}^{p} f_{\ell k}(w_k;\theta_{\ell k}),
\]
where $f_{\ell k}$ is a univariate density for a continuous covariate or a probability mass function for a categorical covariate.
For continuous covariates, we use Gaussian kernels, $f_{\ell k}(w_k;\theta_{\ell k})=\phi(w_k;\mu_{\ell k},\sigma_{\ell k}^2)$, where $\phi(\cdot;\mu,\sigma^2)$ denotes the normal density with mean $\mu$ and variance $\sigma^2$.
For a categorical covariate with $C_k$ levels, coded as $1,\ldots,C_k$, we set $f_{\ell k}(w_k;\theta_{\ell k})=\rho_{\ell k,w_k}$, where $\boldsymbol{\rho}_{\ell k}=(\rho_{\ell k1},\ldots,\rho_{\ell k C_k})$ is the component-specific vector of category probabilities.
We assign independent $\operatorname{Dirichlet}(1,\ldots,1)$ priors to these vectors.
Although the covariates are assumed to be independent within each component, the mixture model can capture dependence among them through the shared latent component structure.

For the stratum-specific mixing proportions $\boldsymbol{\pi}_v=(\pi_{v1},\ldots,\pi_{vL})$, we assign independent symmetric Dirichlet priors,
\[
\boldsymbol{\pi}_v \sim \operatorname{Dirichlet}(\alpha/L,\ldots,\alpha/L), \quad v=1,\ldots,K,
\]
where $\alpha>0$ is the total concentration parameter.
We fix $L$ in advance and choose a small $\alpha$ to encourage sparse mixing proportions within each stratum \citep{rousseau2011asymptotic}.
We also assign prior distributions $p(\theta_{\ell k})$ to the parameters of the shared mixture components.

The LCM model in (\ref{eq:LCM}) achieves partial pooling of covariate distributions through the shared mixture components $h_\ell(w)$.
This structure allows information from other strata to contribute to the estimation of the shared component parameters, enabling the so-called ``borrowing strength'' across strata.
This borrowing strength is intended to improve the stability of the estimated covariate distribution $f_v(w)$, particularly when the stratum-specific sample size $n_v$ is small.
At the same time, the stratum-specific mixing proportions $\pi_{v\ell}$ allow the covariate distributions to differ across strata.

\subsection{Posterior Computation\label{subsec:posterior_computation}}

Let $w_{vi}=(w_{vi1},\ldots,w_{vip})$ denote the observed covariate vector for the $i$th individual in stratum $v$, where $i=1,\ldots,n_v$ and $v=1,\ldots,K$.
We introduce a latent indicator variable $z_{vi}\in\{1,\ldots,L\}$ representing the mixture component to which individual $i$ in stratum $v$ belongs.
Then, the LCM model in (\ref{eq:LCM}) can be expressed as
\begin{align*}
W_{vi}\mid(z_{vi}=\ell,\boldsymbol{\theta}_\ell)
&\sim h_\ell(\cdot;\boldsymbol{\theta}_\ell), 
\qquad 
\Pr(z_{vi}=\ell\mid\boldsymbol{\pi}_v)=\pi_{v\ell},
\quad \ell=1,\ldots,L.
\end{align*}
Let $p(\theta_{\ell k})$ denote the prior distribution of $\theta_{\ell k}$, assumed independent across $\ell$ and $k$.
We develop the following Gibbs sampling algorithm to simulate from the posterior distribution of the LCM parameters.

\begin{itemize}

\item[-]
\textbf{(Sampling of $z_{vi}$)}
The full conditional probability of $z_{vi}=\ell$ is proportional to
\[
\pi_{v\ell} \prod_{k=1}^{p} f_{\ell k}(w_{vik};\theta_{\ell k}), \quad \ell=1,\ldots,L.
\]

\item[-]
\textbf{(Sampling of $\pi_{v1},\ldots,\pi_{vL}$)} 
The full conditional distribution of $\boldsymbol{\pi}_v =(\pi_{v1},\ldots,\pi_{vL})$ is $\operatorname{Dirichlet} (\alpha/L+\tilde{n}_{v1},\ldots, \alpha/L+\tilde{n}_{vL})$, where $\tilde{n}_{v\ell} =\sum_{i=1}^{n_v}I(z_{vi}=\ell)$ denotes the number of individuals allocated to component $\ell$ in stratum $v$.

\item[-]
\textbf{(Sampling of $\theta_{\ell k}$)}
For $\ell=1,\ldots,L$ and $k=1,\ldots,p$, the full conditional distribution of $\theta_{\ell k}$ is proportional to
\begin{equation*}
p(\theta_{\ell k}) \prod_{v=1}^{K} \prod_{i=1}^{n_v} f_{\ell k}(w_{vik};\theta_{\ell k}) ^{I(z_{vi}=\ell)}.
\end{equation*}
For a categorical covariate, this is a Dirichlet distribution with parameters $(1+N_{\ell k1},\ldots,1+N_{\ell k C_k})$, where $N_{\ell kc}$ is the number of observations in category $c$ assigned to component $\ell$, pooled across strata.

\end{itemize}

The resulting posterior samples of the mixture proportions and component parameters are used to obtain posterior draws of the stratum-specific covariate distributions $P_v$, which are subsequently incorporated into the estimation of stratum-specific ATEs.

\subsection{Posterior Inference for Stratum-Specific ATEs\label{subsec:posterior_ate}}

We now describe how the posterior samples of the LCM are used to estimate the stratum-specific ATEs defined in Section \ref{sec:preliminaries}.
Let $m(a,v,w;\beta)$ denote the outcome regression function parameterized by $\beta$, where $m(a,v,w;\beta)=\mathbb{E}[Y\mid A=a,V=v,W=w;\beta]$.
The outcome regression model and the LCM for the covariate distributions are fitted separately, allowing the proposed approach to be combined with different Bayesian outcome regression models.
We assume independent priors for the parameters of these models and separate likelihood contributions, so that their posterior distributions factorize.

Suppose that we obtain $S$ posterior samples $\{\beta^{(s)}\}_{s=1}^{S}$ from the outcome regression model and $\{(\boldsymbol{\pi}^{(s)},\boldsymbol{\theta}^{(s)})\}_{s=1}^{S}$ from the LCM, where $\boldsymbol{\pi}$ and $\boldsymbol{\theta}$ collect all mixing proportions and component parameters, respectively.
These posterior samples are paired independently across the two models.
For each posterior iteration $s$, the stratum-specific covariate density is given by
\[
f_v^{(s)}(w) = \sum_{\ell=1}^{L} \pi_{v\ell}^{(s)} h_\ell(w;\boldsymbol{\theta}_{\ell}^{(s)}),
\]
where $\boldsymbol{\theta}_{\ell}$ denotes the parameters of the $\ell$th mixture component.
Using this density, a posterior draw of the stratum-specific ATE is obtained as
\begin{align}
\tau^{(s)}(v) &= \int \left\{ m(1,v,w;\beta^{(s)}) - m(0,v,w;\beta^{(s)}) \right\} f_v^{(s)}(w)\,dw \nonumber\\
&= \sum_{\ell=1}^{L} \pi_{v\ell}^{(s)} \int \left\{ m(1,v,w;\beta^{(s)}) - m(0,v,w;\beta^{(s)}) \right\} h_\ell(w;\boldsymbol{\theta}_{\ell}^{(s)})\,dw.
\label{eq:posterior_ate}
\end{align}
For categorical covariates, the integrals are understood to include summation over their possible values.

The component-specific integrals in (\ref{eq:posterior_ate}) can be evaluated using numerical integration methods appropriate for the outcome regression model.
For example, when the outcome regression is a logistic model with a linear predictor in $W$ and the mixture components are Gaussian, the integrals can be reduced to one-dimensional Gaussian integrals and evaluated using Gaussian quadrature.
For more flexible outcome models, such as Bayesian additive regression trees, the integrals can be approximated using Monte Carlo methods, including Latin-hypercube sampling.

Repeating this procedure for $s=1,\ldots,S$ yields posterior samples of the stratum-specific ATEs.
These samples can be used to obtain posterior point estimates and credible intervals.
By combining posterior draws of the outcome regression model and the stratum-specific covariate distributions at each iteration, the proposed approach incorporates uncertainty from both models into the resulting posterior inference.


\section{Simulation Study}
\label{sec:simulation}

We conducted simulation studies to evaluate the performance of the proposed LCM approach in estimating stratum-specific ATEs, particularly in sparsely populated strata.
First, we considered a setting in which the conditional treatment effect function was known, allowing us to examine the estimation of stratum-specific covariate distributions without uncertainty from the outcome regression model.
Next, we evaluated stratum-specific ATE estimation when the outcome regression model was estimated from observed data.
Finally, we conducted a sensitivity analysis using Bayesian additive regression trees to examine the performance of the proposed approach with a flexible outcome regression model.

\subsection{Simulation with a Known Treatment Effect Function}
\label{subsec:known_g}

First, we considered a simulation setting in which the conditional treatment effect function was known.
This setting allowed us to isolate the effect of estimating the stratum-specific covariate distributions on the resulting ATE estimates.
We considered three groups with different covariate distributions, each containing four strata with sample sizes $n_v=200,80,20,$ and $5$.
This yielded $K = 12$ strata with a total sample size of $n = 915$.

For each stratum, a four-dimensional covariate vector $W$ was generated from a mixture of four multivariate Gaussian distributions with covariance matrix $I_4$ and mean vectors, $\boldsymbol{\mu}_1 = (-2,0,0,0)^\top$, $\boldsymbol{\mu}_2 = (0,0,0,0)^\top$, $\boldsymbol{\mu}_3 = (2,0,0,0)^\top$ and $\boldsymbol{\mu}_4 = (4,0,0,0)^\top$.
The mixing proportions for the three groups were specified as $\boldsymbol{\pi}_1=(0.75,0.20,0.05,0)$, $\boldsymbol{\pi}_2=(0.05,0.75,0.20,0)$ and $\boldsymbol{\pi}_3=(0,0.05,0.75,0.20)$.
Within each group, the strata shared the same covariate distribution but had different sample sizes.

We specified the known conditional treatment effect function as
\begin{equation}
g(w)
=
\operatorname{expit}(c_1+w^\top\boldsymbol{b}_1)
-
\operatorname{expit}(c_0+w^\top\boldsymbol{b}_0),
\label{eq:known_g}
\end{equation}
where $\operatorname{expit}(x)=\{1+\exp(-x)\}^{-1}$,
$c_0=-1$, $c_1=-0.8$,
$\boldsymbol{b}_0=(0.50,-0.25,0.15,0)^\top$,
and $\boldsymbol{b}_1=(1.30,-0.65,0.15,0)^\top$.
The true stratum-specific ATEs for Groups 1, 2, and 3 are approximately $-0.0173$, $0.1126$, and $0.2706$, respectively.
Thus, differences in the ATEs across groups arise solely from differences in their covariate distributions.

We compared the proposed LCM approach with the empirical distribution (Empirical), Bayesian bootstrap (BB), and hierarchical Bayesian bootstrap (HBB).
We also considered an oracle-group benchmark in which the true grouping of strata with identical covariate distributions was known and observations were pooled within each group to estimate the corresponding covariate distribution. 
Unlike an oracle using the true covariate distribution, this benchmark retained uncertainty in the estimation of the group-specific distribution.
For the LCM, we set the number of mixture components to $L=12$ and the total Dirichlet concentration parameter to $\alpha=0.1$.
We assigned normal priors with a standard deviation $2.5$ to the component means and Gamma priors with shape 3 and rate 2 to the component precisions.
After 1,000 burn-in iterations, we retained 500 posterior draws, keeping every second draw.
For HBB, we set the concentration parameter to $M=100$.
The integrals were evaluated using Gaussian quadrature with 30 nodes.
We conducted 1,000 simulation replications to evaluate the estimation performance.

\begin{figure}[tbp]
\centering
\includegraphics[width=1\textwidth]{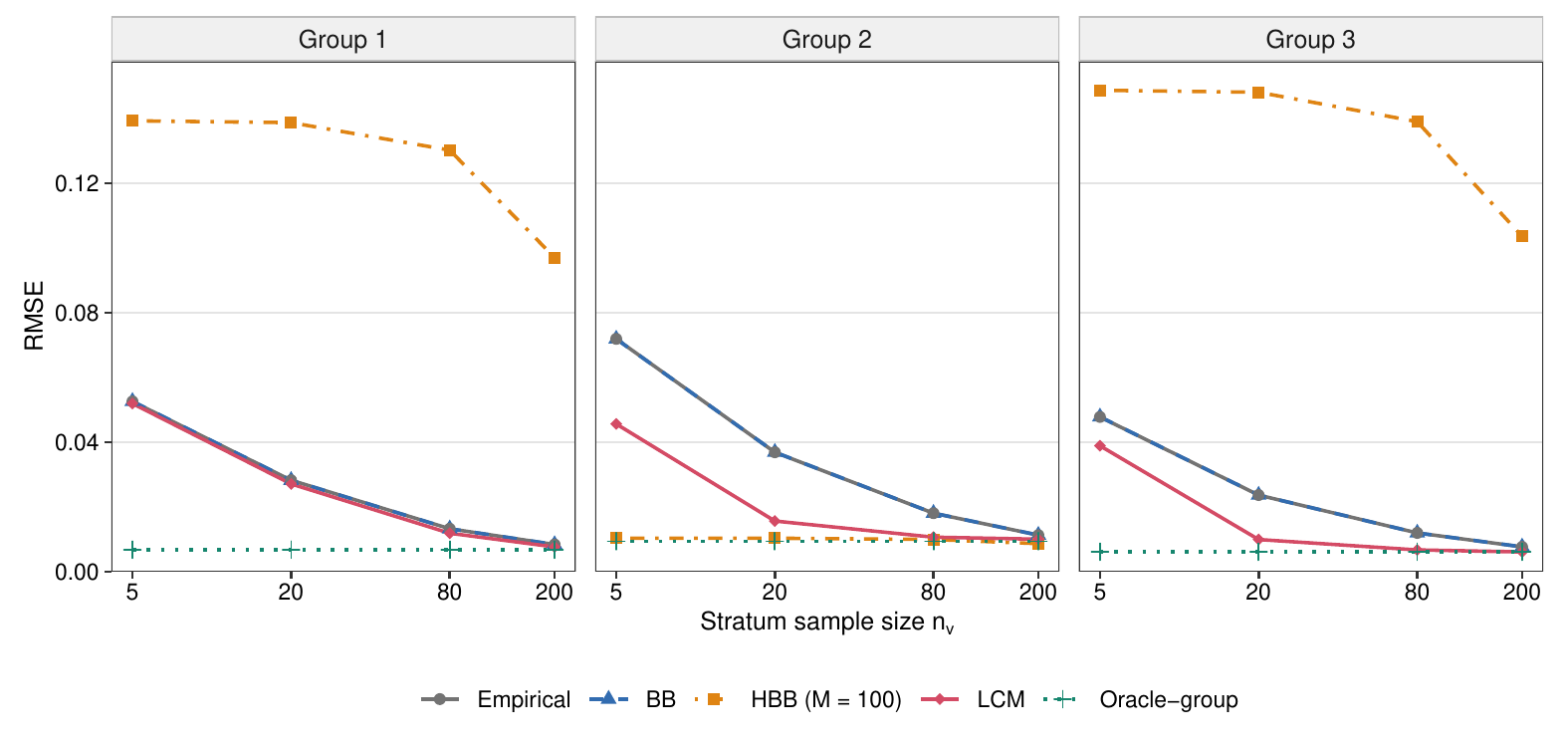}
\caption{Root mean squared error (RMSE) of stratum-specific ATE estimates in the simulation with a known treatment effect function, across distributional groups and stratum sample sizes.}
\label{fig:known_g_rmse}
\end{figure}

Figure \ref{fig:known_g_rmse} shows the RMSEs of the estimated stratum-specific ATEs across the three distributional groups.
As the stratum sample size decreases, the RMSEs of the empirical distribution and BB increase, whereas the proposed LCM approach generally exhibits smaller RMSEs, particularly in sparsely populated strata.
However, the magnitude of the improvement varies across groups.
For example, at $n_v=5$, the RMSE of LCM is approximately 0.046 in Group 2, compared with 0.072 for BB, while the difference between the two methods is relatively small in Group 1.
The HBB performs well in Group 2 but exhibits substantially larger RMSEs in Groups 1 and 3, illustrating the potential limitations of borrowing information toward a common distribution when the covariate distributions differ across strata.

\begin{figure}[tbp]
\centering
\includegraphics[width=\textwidth]{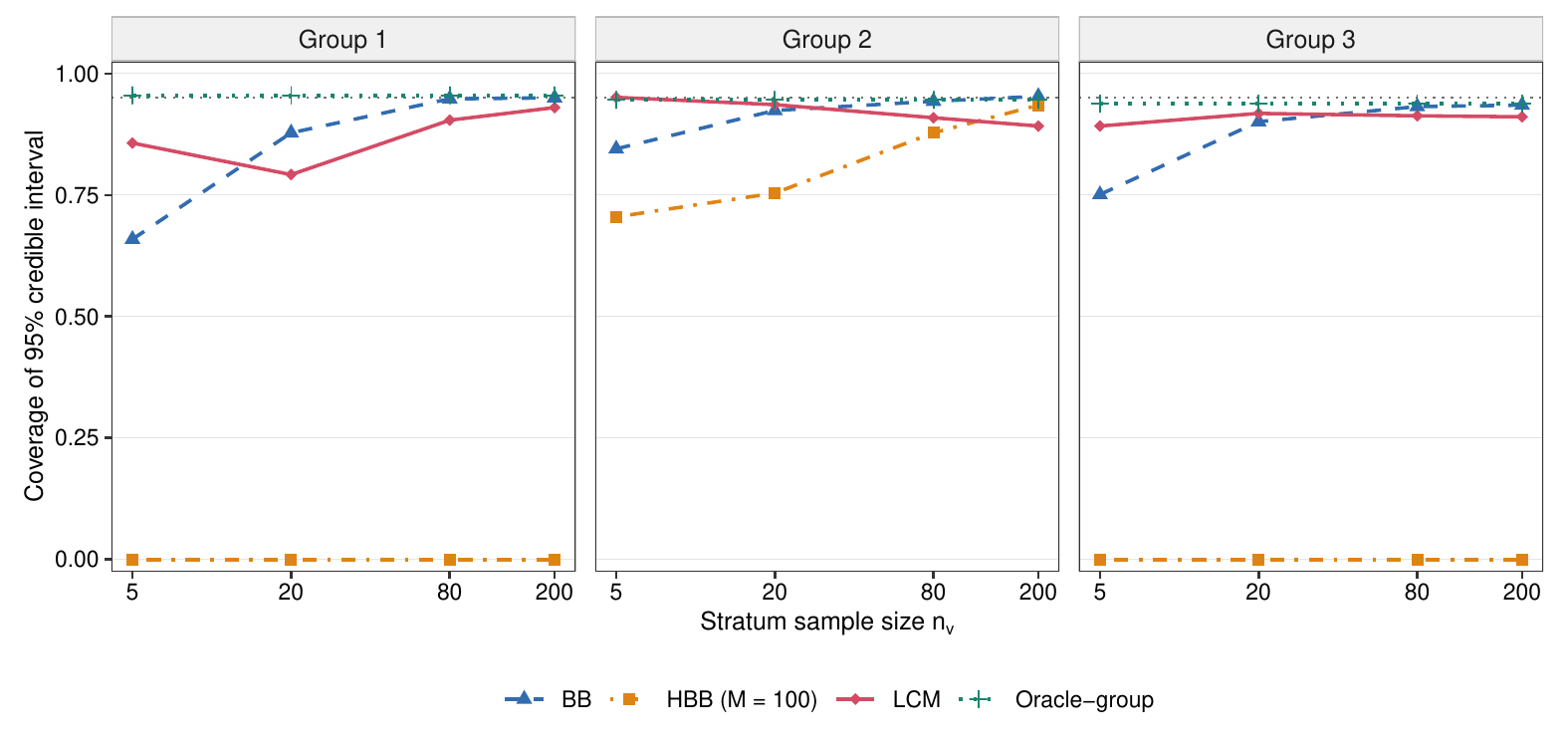}
\caption{Empirical coverage probabilities of nominal 95\% credible intervals in the simulation with a known treatment effect function. The horizontal reference line indicates the nominal coverage level of 0.95.}
\label{fig:known_g_coverage}
\end{figure}

Figure~\ref{fig:known_g_coverage} shows the empirical coverage probabilities of nominal 95\% credible intervals.
In the sparsest strata, LCM generally achieves higher coverage than BB despite producing shorter credible intervals (Figure~S1 in the Supplementary Material).
However, this advantage is not uniform.
For example, in Group 1 with $n_v=20$, LCM achieves a coverage probability of 0.79, compared with 0.88 for BB, while its credible intervals are considerably narrower.
This suggests that the reduction in posterior uncertainty through information borrowing may not always be accompanied by a corresponding reduction in sampling variability.

We further examined the information-borrowing behavior of LCM using posterior support diagnostics (Figures~S2 and S3 in the Supplementary Material).
Figure~S2 shows that external support generally increases as the target-stratum sample size decreases.
A substantial proportion of this external support is attributed to strata within the same distributional group (Figure~S3), although support from other groups is also present.
These findings illustrate how LCM shares information across strata under the present simulation setting.
Additional simulations investigating different forms of distributional heterogeneity are presented in Appendix~B of the Supplementary Material (Figures~S4--S11).

\subsection{Simulation with an Estimated Outcome Regression Model}
\label{subsec:full_causal}

Next, we considered a simulation setting in which both the outcome regression function and stratum-specific covariate distributions were estimated from the observed data.
We used the same covariate distributions and stratum sample sizes as in Section \ref{subsec:known_g}.
The treatment assignment was generated according to
\[
\Pr(A_i=1\mid V_i=v,W_i=w) = \operatorname{expit} \left(\eta_{G(v)}+w^\top\boldsymbol{\gamma}\right),
\]
where $G(v)\in\{1,2,3\}$ denotes the distributional group to which stratum $v$ belongs, $\boldsymbol{\gamma}=(0.4,0.2,0.1,0)^\top$, and $(\eta_1,\eta_2,\eta_3)=(0.57002,-0.11829,-0.91829)$.
The group-specific intercepts were calibrated to yield a marginal treatment probability of approximately 0.5 within each group.

We generated the binary outcome from the following logistic regression model:
\[
\Pr(Y_i=1\mid A_i=a,V_i=v,W_i=w) = \operatorname{expit} (c_a+w^\top\boldsymbol{b}_a), \quad a=0,1,
\]
where the coefficients were specified as in Section \ref{subsec:known_g}.
This specification includes treatment--covariate interactions, so that the conditional treatment effect varies with $W$.
The outcome regression function is common across strata, and differences in the true stratum-specific ATEs arise solely from differences in the covariate distributions.

For estimation, we fitted a Bayesian logistic regression model with treatment-specific intercepts and regression coefficients, using all observations across the 12 strata.
We assigned independent $\text{N}(0,3^2)$ priors to the regression parameters.
Posterior sampling was performed using Stan with two chains, each consisting of 500 warm-up iterations and 1,000 sampling iterations.
We retained 500 posterior draws for standardization.

We compared the proposed LCM approach with Empirical, BB, and HBB, using the same settings for the covariate distribution models as in Section \ref{subsec:known_g}.
We additionally considered an oracle-distribution benchmark that used the true stratum-specific covariate distributions while retaining posterior uncertainty in the outcome regression model.
All methods used the same posterior draws of the outcome regression function, which were combined with the corresponding covariate distribution draws at each iteration.
For LCM, the component-specific integrals were evaluated using Gaussian quadrature with 40 nodes.
We conducted 1,000 simulation replications and evaluated the methods using bias, RMSE, credible interval width, and empirical coverage probability of nominal 95\% credible intervals.

\begin{figure}[tbp]
\centering
\includegraphics[width=\textwidth]{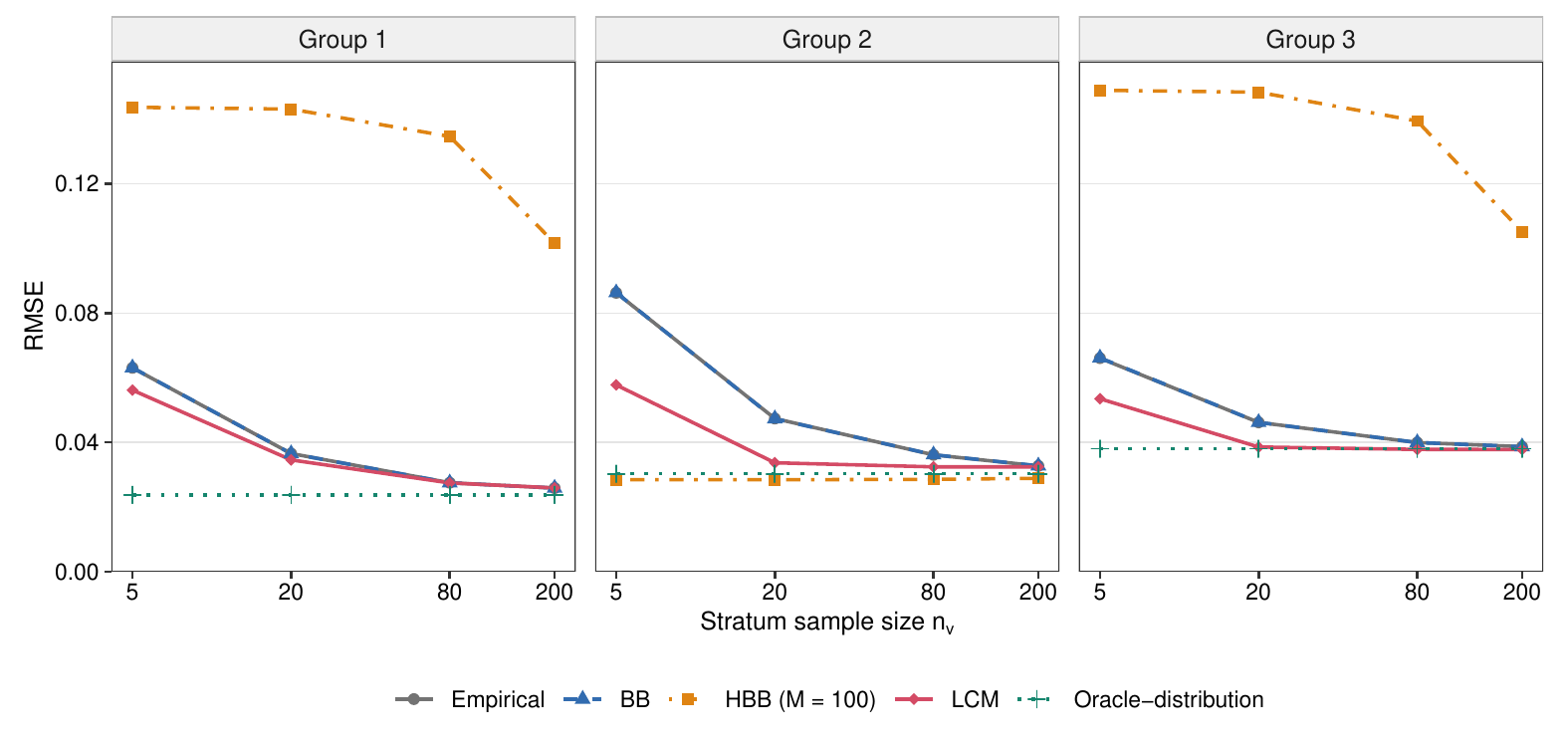}
\caption{Root mean squared error (RMSE) of stratum-specific ATE estimates in the simulation with Bayesian logistic outcome regression across distributional groups and stratum sample sizes.}
\label{fig:full_causal_rmse}
\end{figure}

Figure \ref{fig:full_causal_rmse} shows the RMSEs of the estimated stratum-specific ATEs.
As the stratum sample size decreases, the RMSEs of Empirical and BB increase, whereas the proposed LCM approach generally exhibits smaller RMSEs, particularly in sparsely populated strata.
At $n_v=5$, LCM achieves smaller RMSEs than Empirical and BB in all three distributional groups, although the magnitude of the improvement varies across groups.
For example, in Group 2, the RMSE is approximately 0.058 for LCM, compared with 0.086 for BB.
The oracle-distribution benchmark exhibits smaller RMSEs, indicating that errors in estimating the stratum-specific covariate distributions contribute to the remaining estimation error.

\begin{figure}[tbp]
\centering
\includegraphics[width=\textwidth]{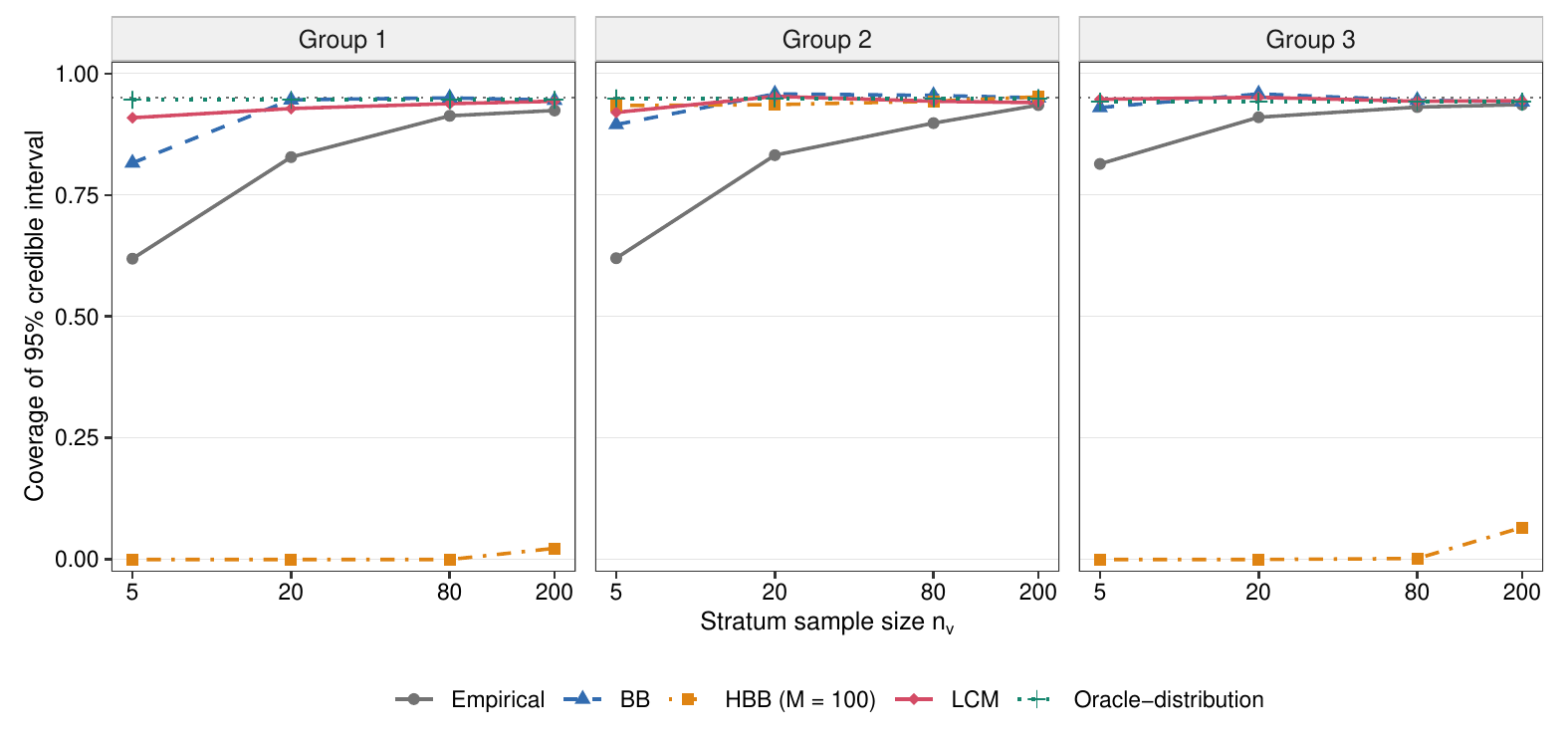}
\caption{Empirical coverage probabilities of nominal 95\% credible intervals in the simulation with Bayesian logistic outcome regression across distributional groups and stratum sample sizes. The dotted horizontal line indicates the nominal coverage level.}
\label{fig:full_causal_coverage}
\end{figure}

Figure \ref{fig:full_causal_coverage} shows the empirical coverage probabilities of nominal 95\% credible intervals.
In the sparsest strata, Empirical exhibits substantial undercoverage, whereas BB improves coverage by incorporating uncertainty in the covariate distributions.
The proposed LCM approach generally achieves higher coverage probabilities than Empirical and BB while producing shorter credible intervals than BB.
At $n_v=5$, the coverage probabilities of LCM range from approximately 0.91 to 0.95 across the three groups, compared with 0.62 to 0.81 for Empirical.
However, the coverage probabilities of LCM remain below the nominal level in some settings.

The performance of HBB differs substantially across distributional groups.
Although HBB achieves a relatively small RMSE in Group 2, it exhibits substantially larger RMSEs in Groups 1 and 3.
Figure~S13 in the Supplementary Material shows that HBB also exhibits larger discrepancies from the oracle-distribution benchmark in Groups 1 and 3.
Furthermore, its relatively narrow credible intervals in these groups (Figure~S12) are accompanied by substantial undercoverage.
These findings are consistent with the influence of borrowing information toward a pooled covariate distribution when the stratum-specific distributions are heterogeneous.

Overall, these results suggest that, under the present simulation setting with treatment--covariate interactions and a correctly specified outcome regression model, improvements in the estimation of stratum-specific covariate distributions can contribute to more accurate estimation of stratum-specific ATEs, although improved interval calibration is not guaranteed.

\subsection{Outcome Regression Using Bayesian Additive Regression Trees}
\label{subsec:bart}

We further examined whether the performance of the proposed LCM approach depended on the use of a correctly specified parametric outcome regression model.
We used the same covariate distributions, treatment assignment mechanism, and outcome-generating model as in Section \ref{subsec:full_causal}, but replaced the Bayesian logistic regression model used for estimation with Bayesian additive regression trees \citep[BART;][]{chipman2010bart}.
We fitted separate logit-BART models for the treated and untreated groups to estimate the outcome regression functions
\[
m_a(w)=\Pr(Y=1\mid A=a,W=w),
\quad a=0,1.
\]
Each model was fitted using observations from all strata within the corresponding treatment group.
We used 200 trees and retained 200 posterior draws after 1,000 burn-in iterations, keeping every fifth draw.
The BART hyperparameters were set to $k=2$, $\mathrm{power}=3$, and $\mathrm{base}=0.95$.

Unlike the logistic regression model, the BART outcome regression functions do not permit the component-specific integrals to be reduced to one-dimensional Gaussian integrals.
We therefore approximated these integrals using Latin-hypercube sampling, with 32 integration points per Gaussian mixture component for LCM.
For the oracle-distribution benchmark, we used 512 integration points per true Gaussian component.
As in the preceding simulation, all methods used the same outcome regression posterior draws, which were paired with the corresponding covariate distribution draws.
We evaluated the methods over 1,000 simulation replications.

\begin{figure}[tbp]
\centering
\includegraphics[width=\textwidth]{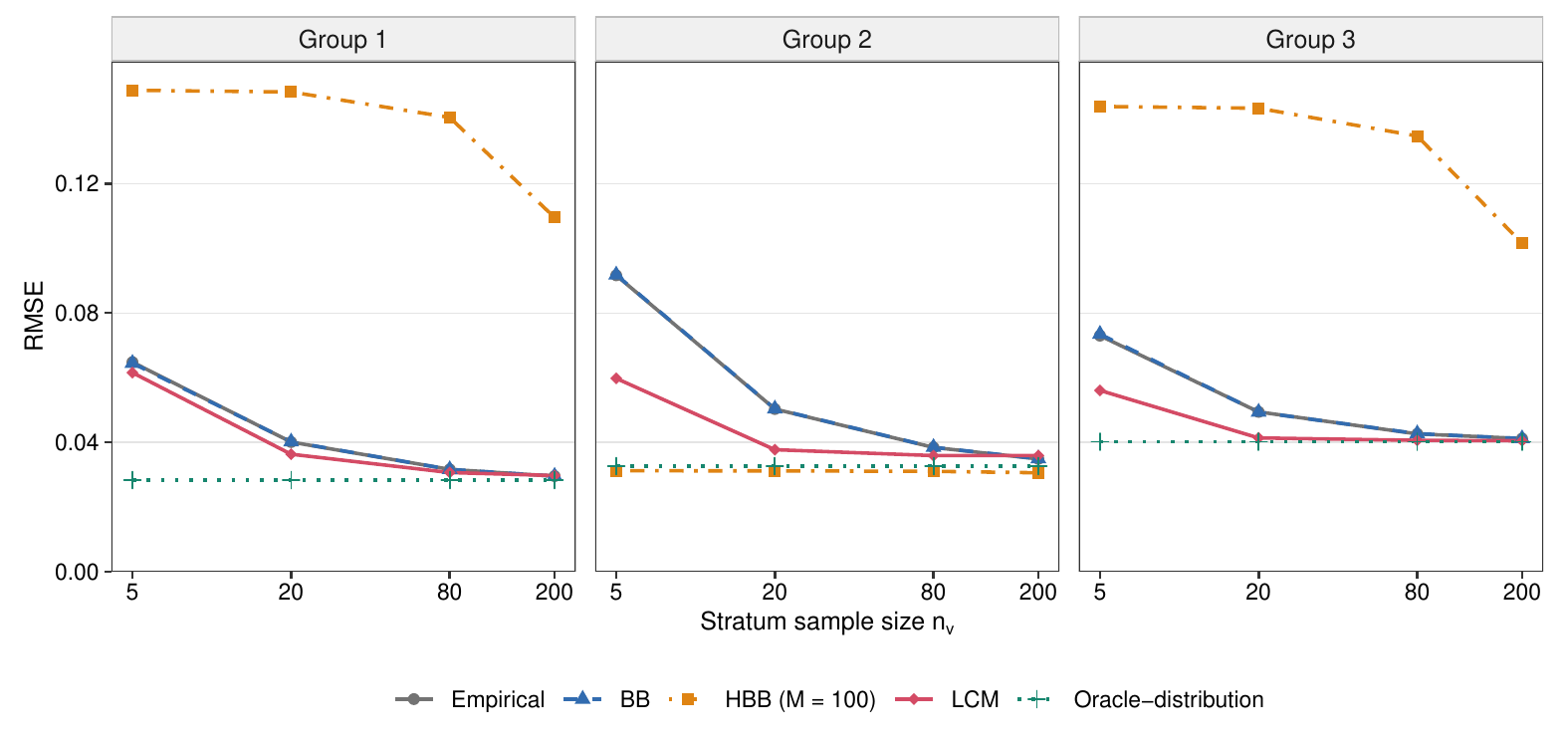}
\caption{Root mean squared error (RMSE) of stratum-specific ATE estimates using BART outcome regression across distributional groups and stratum sample sizes.}
\label{fig:bart_rmse}
\end{figure}

Figure \ref{fig:bart_rmse} shows the RMSEs of the estimated stratum-specific ATEs.
The proposed LCM approach generally achieves smaller RMSEs than Empirical and BB in sparsely populated strata, although the magnitude of the improvement varies across distributional groups.
For example, at $n_v=5$, the RMSE in Group 2 is approximately 0.060 for LCM, compared with 0.092 for BB.
In Group 1, however, the improvement is relatively small.
The performance of HBB also differs across groups, with relatively small RMSEs in Group 2 but substantially larger RMSEs in Groups 1 and 3.

\begin{figure}[tbp]
\centering
\includegraphics[width=\textwidth]{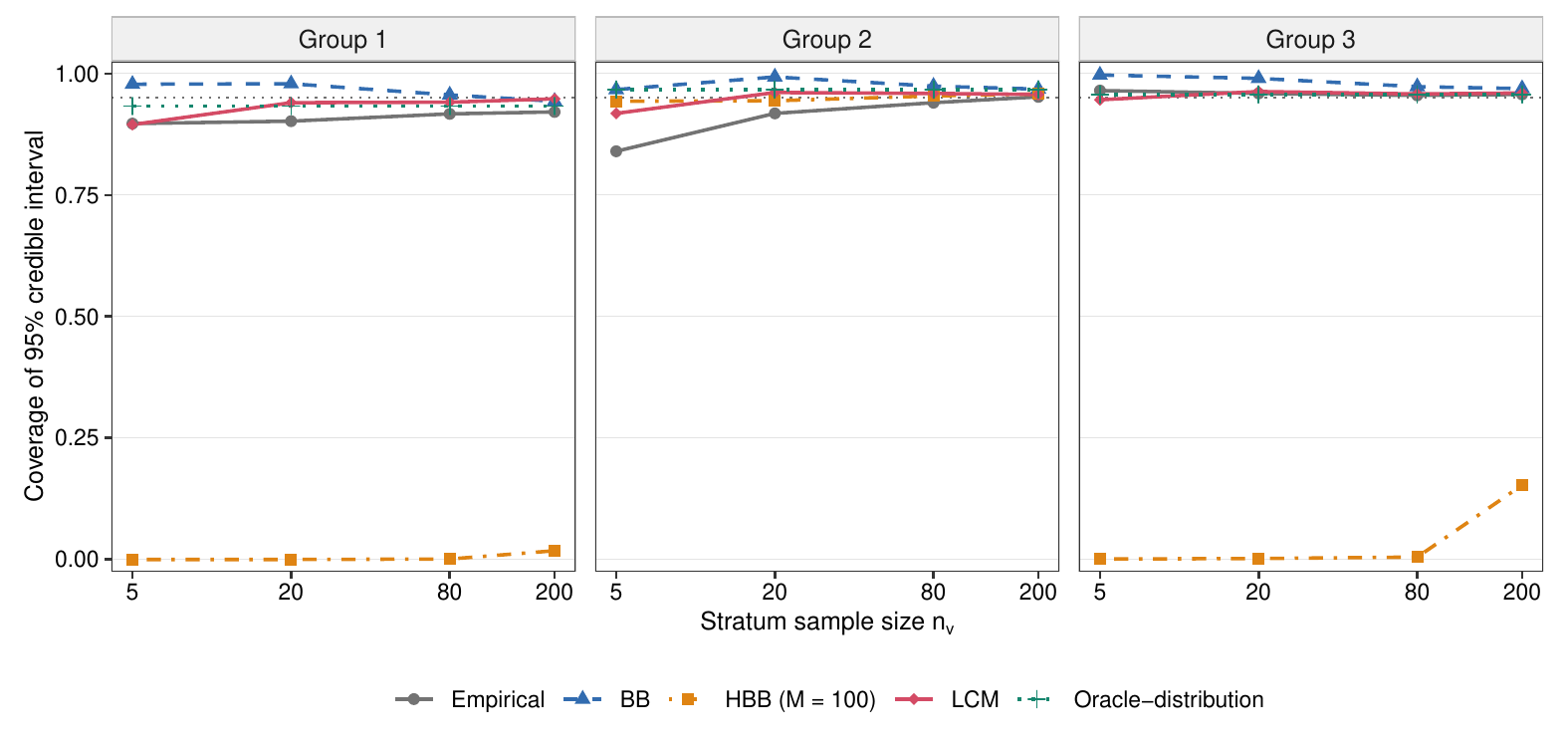}
\caption{Empirical coverage probabilities of nominal 95\% credible intervals using BART outcome regression. The dotted horizontal line indicates the nominal coverage probability of 0.95.}
\label{fig:bart_coverage}
\end{figure}

Figure~\ref{fig:bart_coverage} shows the empirical coverage probabilities of nominal 95\% credible intervals.
The coverage performance of LCM is less uniform than in the preceding simulation with Bayesian logistic regression.
In Group 2, LCM improves coverage relative to Empirical in the sparsest stratum, whereas the improvement is limited in Group 1.
In Group 3, Empirical exhibits slightly higher coverage than LCM.
Figure~S16 in the Supplementary Material shows that BB produces wider credible intervals than LCM in the sparsest strata across all three groups, although higher coverage does not necessarily correspond to lower RMSE.

The oracle-distribution comparison (Figure~S17 in the Supplementary Material) shows that LCM has a smaller RMSE of the posterior-mean discrepancy than Empirical and BB in the sparsest strata across all three groups.
This suggests that the RMSE improvement associated with LCM is not restricted to correctly specified parametric outcome regression under the present data-generating mechanism.
Nevertheless, improved covariate distribution estimation does not necessarily ensure better interval calibration when uncertainty and estimation error in the outcome regression remain substantial.
The support diagnostics (Figures~S18 and S19 in the Supplementary Material) further illustrate substantial borrowing from other strata, with a considerable share associated with the same distributional group.
    

\section{Case Study}
\label{sec:application}

\subsection{Dataset and Model}
We illustrated the proposed method using observational data on right heart catheterization (RHC) from the Study to Understand Prognoses and Preferences for Outcomes and Risks of Treatments (SUPPORT) study \citep{connorsEffectivenessRightHeart1996, smithIntroductionComputationalCausal2022}.
The original dataset contained 5,735 patients. 
We defined $A_i=1$ if patient $i$ received RHC and $A_i=0$ otherwise, and used death within 180 days as the binary outcome ($Y_i=1$ for death). 
The estimand is the stratum-specific average treatment effect on the mortality risk-difference scale, $\tau(v)=\mathbb{E} \{Y_i(1)-Y_i(0)\mid V_i=v\}$, under the identification assumptions described in the Methods section.

Strata were defined by all combinations of four binary diagnostic indicators, corresponding to respiratory, cardiovascular, hematologic, and sepsis-related conditions. 
Of the 16 possible combinations, we excluded the stratum with all four indicators equal to one because, after the body-weight eligibility restriction, it contained only two patients, neither of whom received RHC.
We also excluded patients with missing or zero body weight and observations with missing analysis variables. 
The resulting complete-case sample comprised 5,218 patients across 15 strata, with stratum sizes ranging from 9 to 1,305.
The covariate vector $W_i$ included 21 continuous and 19 categorical variables, including demographic characteristics, physiological measurements, prognostic scores, and medical history. 
The four indicators defining $V_i$ were not included again in $W_i$.

Our primary outcome model was Bayesian logistic regression with stratum-specific intercepts and treatment coefficients and common covariate coefficients,
\[
\operatorname{logit}\{m(a,v,w)\}
 =\omega_0+\omega_v+\boldsymbol{x}(w)^\top\boldsymbol{\omega}_W
 +a\omega_v^{\star},
\]
where $\boldsymbol{x}(w)$ contains the continuous covariates and indicator variables for categorical covariates (55 columns in total). 
All regression coefficients were assigned independent $\text{N}(0,3^2)$ priors. 
Continuous covariates were used on their original scales in the outcome model. 
We ran four Stan chains with 2,000 warm-up and 3,750 post-warm-up iterations per chain, retaining every third iteration, for 5,000 posterior draws in total.

We compared Empirical, BB, HBB ($M=100$), and LCM standardization.
In the LCM analysis, the continuous and categorical covariates were modeled jointly using 60 mixture components shared across strata, with stratum-specific mixing proportions having symmetric Dirichlet priors with total concentration parameter $\alpha=0.1$ (i.e., $\alpha/L$ per component). 
Continuous covariates were standardized internally for LCM fitting; draws used for standardization were returned to their original scales. 
We assigned normal priors with a standard deviation $2.5$ to the component means and Gamma priors with shape 3 and rate 2 to the component precisions.
After 1,000 burn-in iterations, we retained 1,000 posterior draws, keeping every second draw.
For standardization with the primary outcome model, we independently paired 500 LCM posterior draws with draws from the outcome model and used 500 Monte Carlo covariate samples per LCM draw and stratum. 
For each method, we summarized the posterior distribution of the stratum-specific risk difference by its mean and 95\% credible interval.
As a sensitivity analysis, we also considered outcome regression using BART, with the implementation details and results provided in the Supplementary Material.

\subsection{Results}
Figure~\ref{fig:rhc15_stan_hte} presents the posterior means and 95\% credible intervals of the stratum-specific mortality risk differences obtained using the Bayesian logistic outcome model.
Across all four methods, the credible intervals exclude zero in the same two strata, corresponding to patients with the respiratory indicator alone ($n_v=1{,}245$) and the cardiovascular indicator alone ($n_v=1{,}305$).
For LCM, the posterior means (95\% credible intervals) are $0.075$ $(0.015, 0.129)$ and $0.100$ $(0.053, 0.151)$, respectively.
The credible intervals include zero in the remaining 13 strata.

The empirical and BB analyses yielded nearly identical posterior means, and the LCM estimates were generally similar. 
Differences among the methods were more apparent in the interval widths for smaller strata. 
In all eight strata with fewer than 100 patients, the 95\% credible intervals from LCM were narrower than those from HBB. 
In three of these strata, the LCM interval width fell between those of BB and HBB, while in the remaining five it was smaller than both (Figure~S21).

The LCM support diagnostics show that external support tends to increase as the stratum sample size decreases (Figure~S22 in the Supplementary Material).
The support matrix (Figure~S23) further illustrates how information is shared across strata through the common mixture components.
These diagnostics characterize the attribution of support across strata rather than increases in effective sample size.

\begin{figure}[tbp]
\centering
\includegraphics[width=\textwidth]{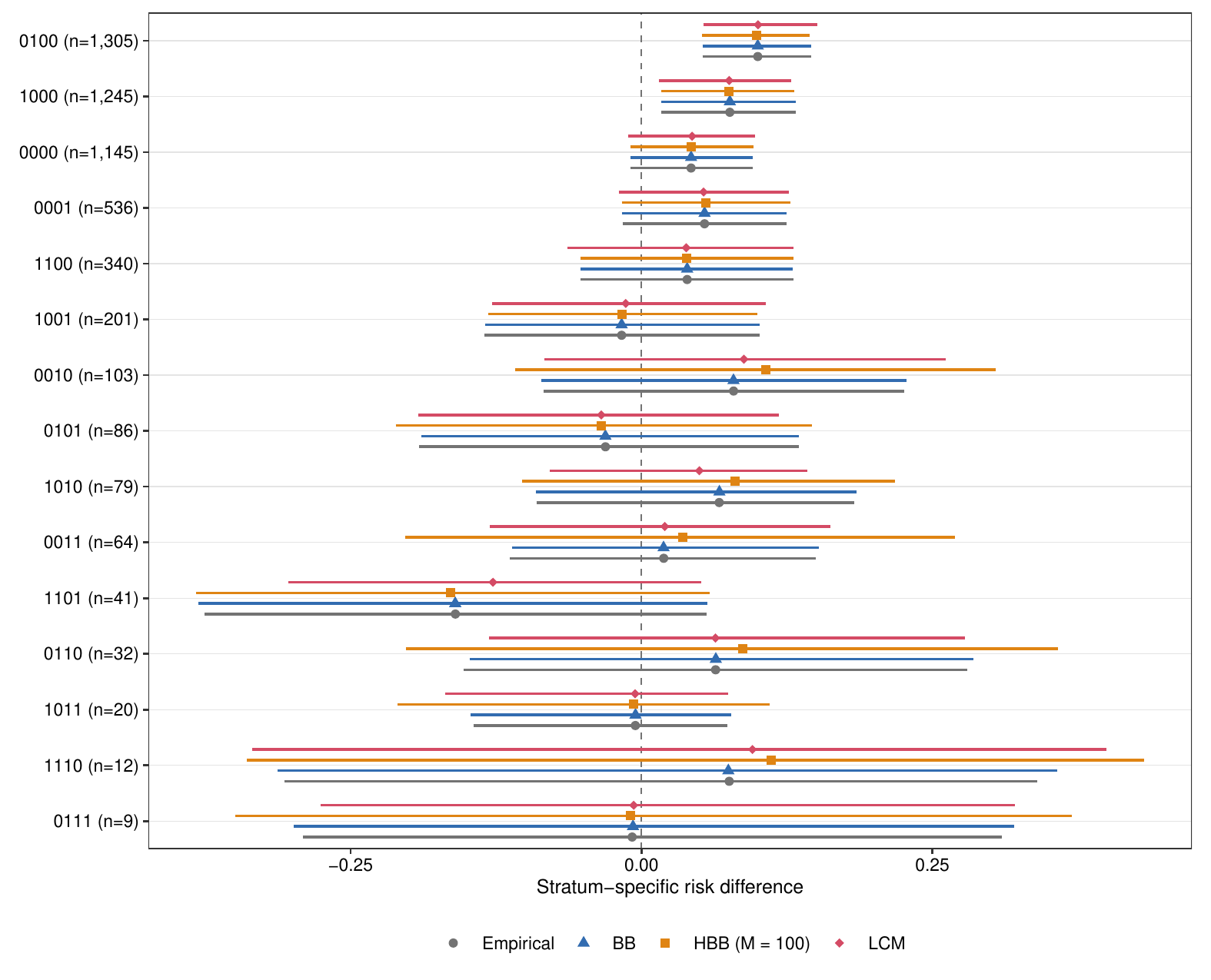}
\caption{Posterior means and 95\% credible intervals of the stratum-specific mortality risk differences for RHC under the Bayesian logistic outcome model. Results are shown for standardization using the empirical distribution (Empirical), Bayesian bootstrap (BB), hierarchical Bayesian bootstrap (HBB), and latent cluster mixture (LCM). Strata are identified by the four diagnostic indicators (respiratory, cardiovascular, hematologic, and sepsis, in that order), with sample sizes in parentheses. The dashed vertical line denotes a risk difference of zero.}
\label{fig:rhc15_stan_hte}
\end{figure}


\section{Discussion}
\label{sec:discussion}

In this study, we proposed a Bayesian approach to averaging conditional treatment effects within strata through partial pooling of covariate distributions.
By combining shared mixture components with stratum-specific mixing proportions, LCM allows information borrowing across strata while accommodating differences in their covariate distributions.
This is useful when empirical distributions and the BB rely on sparse within-stratum data. Because the covariate distribution and outcome regression are fitted separately, the proposed approach can also be combined with different outcome models at the standardization stage.
The proposed method is implemented in the R package \texttt{strataLCM}, available at \url{https://github.com/tom-ohigashi/strataLCM}.

Across the simulation studies, LCM often achieved lower root mean squared error than BB in sparsely populated strata, both with a known treatment effect function and with an estimated outcome regression. 
Similar patterns were observed for BART. 
Nevertheless, improvements depended on the distributional setting and were not consistently accompanied by nominal credible interval coverage. 
Better covariate distribution estimates cannot remove outcome regression uncertainty. 
In the RHC application, smaller strata tended to borrow more information from other strata through the shared mixture components. 
LCM yielded narrower credible intervals than HBB in all eight strata with fewer than 100 patients, and all four methods agreed on which strata had intervals excluding zero.

The extent and consequences of information borrowing depend on how well the shared mixture components capture similarities among stratum-specific distributions. 
LCM adjusts borrowing through stratum-specific weights on shared components. 
Additional simulations suggested some stability when incompatible strata were introduced or when distributions differed in their tails. 
However, the results also showed that performance could deteriorate at intermediate degrees of distributional separation and under model misspecification. 
Thus, borrowing through a flexible mixture model should not be interpreted as a guarantee of improved estimation or interval calibration.

Several limitations remain.
The fitted model assumes conditional independence of covariates within each mixture component; although mixtures can induce dependence marginally, this representation may be insufficient for complex or high-dimensional distributions.
Moreover, integrating over posterior draws of both the outcome model and the covariate distribution can be computationally intensive, particularly with flexible outcome regressions.
Future work may consider more flexible component distributions and computationally efficient approaches to posterior standardization.
Overall, LCM offers a complementary approach to standardization when reliable estimation of stratum-specific covariate distributions is difficult.

\section*{Acknowledgement}
This work was partially supported by JSPS KAKENHI Grant Numbers 24K20739, 24K21420, and 25H00546.

\section*{Data Availability Statement}
The R package \texttt{strataLCM}, which implements the proposed methods, is publicly available on GitHub at \url{https://github.com/tom-ohigashi/strataLCM}.


\newpage

\setcounter{equation}{0}
\setcounter{figure}{0}
\setcounter{table}{0}
\setcounter{page}{1}
\setcounter{section}{0}
\makeatletter

\renewcommand{\thesection}{Appendix \Alph{section}}
\renewcommand{\thesubsection}{\Alph{section}.\arabic{subsection}}
\renewcommand{\theequation}{\Alph{section}.\arabic{equation}}

\renewcommand{\thetable}{S\arabic{table}}
\renewcommand{\tablename}{Table}

\renewcommand{\thefigure}{S\arabic{figure}}
\renewcommand{\figurename}{Figure}

\renewcommand{\bibnumfmt}[1]{[S#1]}
\renewcommand{\citenumfont}[1]{S#1}

\allowdisplaybreaks[4]

\begin{center}
{\Large \bfseries Supplementary Materials for Averaging Conditional Treatment Effects within Strata via Bayesian Partial Pooling of Covariate Distributions by Tomohiro Ohigashi and Shonosuke Sugasawa.\par}
\end{center}
\vspace{1em}

\section{Additional Results for the Simulation with a Known Treatment Effect Function}
\label{supp:known_g_main}

We present additional results for the simulation with a known treatment effect function described in Section 4.1 of the main text, focusing on credible interval widths and the information-borrowing behavior of LCM. The three distributional groups and four stratum sample sizes are as defined in the main text. The empirical method is omitted from the interval-width comparison because it treats the covariate distribution as fixed and, with the conditional treatment effect function known, does not produce a nondegenerate posterior distribution for the stratum-specific ATE.

\begin{figure}[htbp]
\centering
\includegraphics[width=\textwidth]{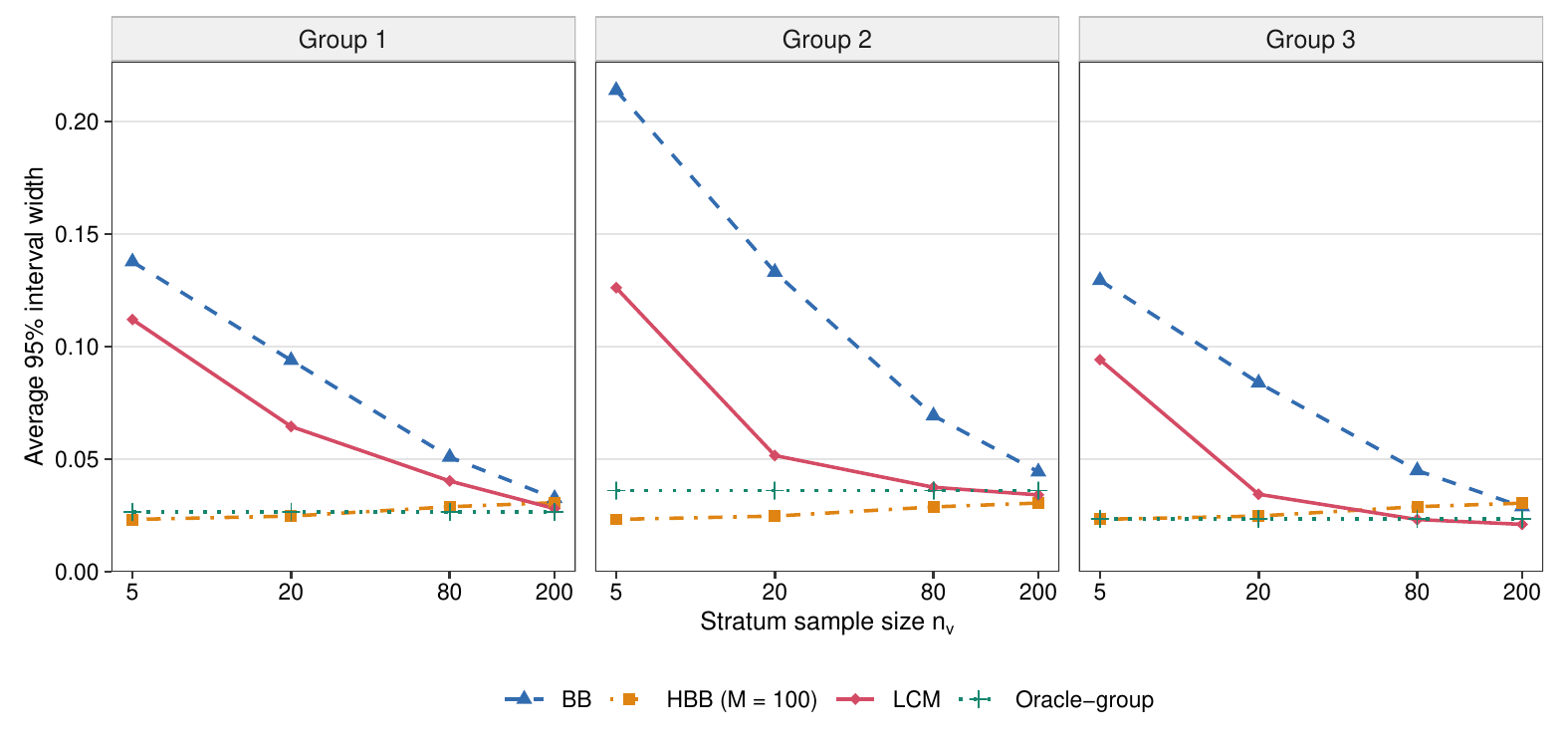}
\caption{Average widths of nominal 95\% credible intervals for the BB, HBB, LCM, and oracle-group methods in the simulation with a known treatment effect function, shown by distributional group and stratum sample size.}
\label{fig:known_g_width}
\end{figure}

Figure~\ref{fig:known_g_width} shows generally shorter LCM intervals than BB intervals in sparse strata. The narrow HBB intervals in some groups should be considered alongside their coverage in the main text.

To describe LCM information sharing, let $n_{u\ell}^{(s)}$ be the number of observations from stratum $u$ allocated to component $\ell$ in posterior draw $s$, and let $n_{\cdot\ell}^{(s)}=\sum_u n_{u\ell}^{(s)}$. We define the allocation-based support attributed to source stratum $u$ for target stratum $v$ by
\[
B_{vu}^{(s)}=\sum_{\ell:n_{\cdot\ell}^{(s)}>0}
\pi_{v\ell}^{(s)}\frac{n_{u\ell}^{(s)}}{n_{\cdot\ell}^{(s)}}.
\]
External support is $\sum_{u\ne v}B_{vu}^{(s)}$, and its within-group share is the fraction attributed to other strata in the same distributional group. The diagnostics are calculated for each posterior draw and then averaged over draws and, in simulations, replications. Row sums may be below one because components with no allocated observations are excluded. These quantities describe support attribution rather than effective sample size.

\begin{figure}[htbp]
\centering
\includegraphics[width=\textwidth]{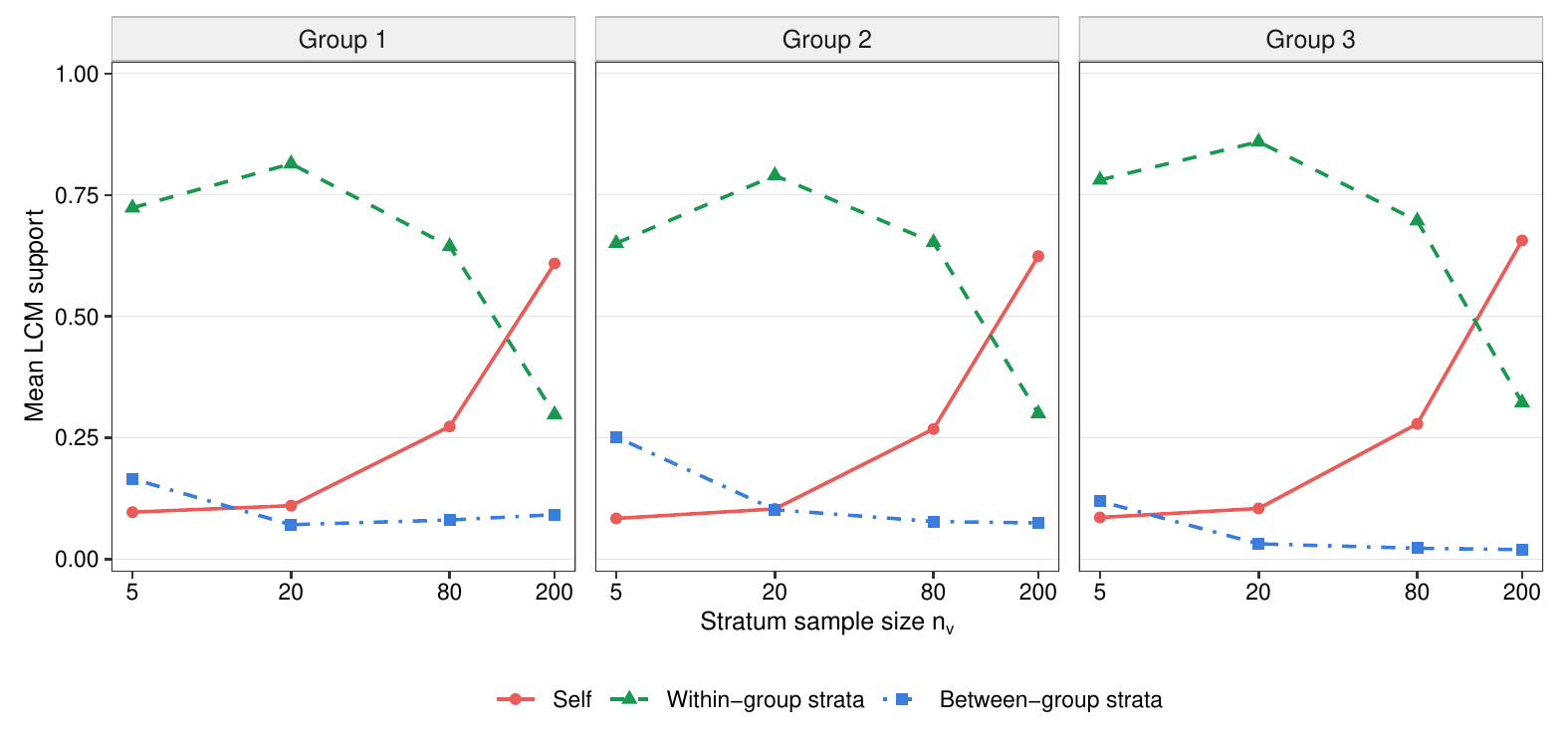}
\caption{Mean LCM support attributed to the target stratum (self), other strata within the same distributional group, and strata in different distributional groups in the simulation with a known treatment effect function. The small amount of posterior mass allocated to empty mixture components is not displayed.}
\label{fig:known_g_support}
\end{figure}

\begin{figure}[htbp]
\centering
\includegraphics[width=\textwidth]{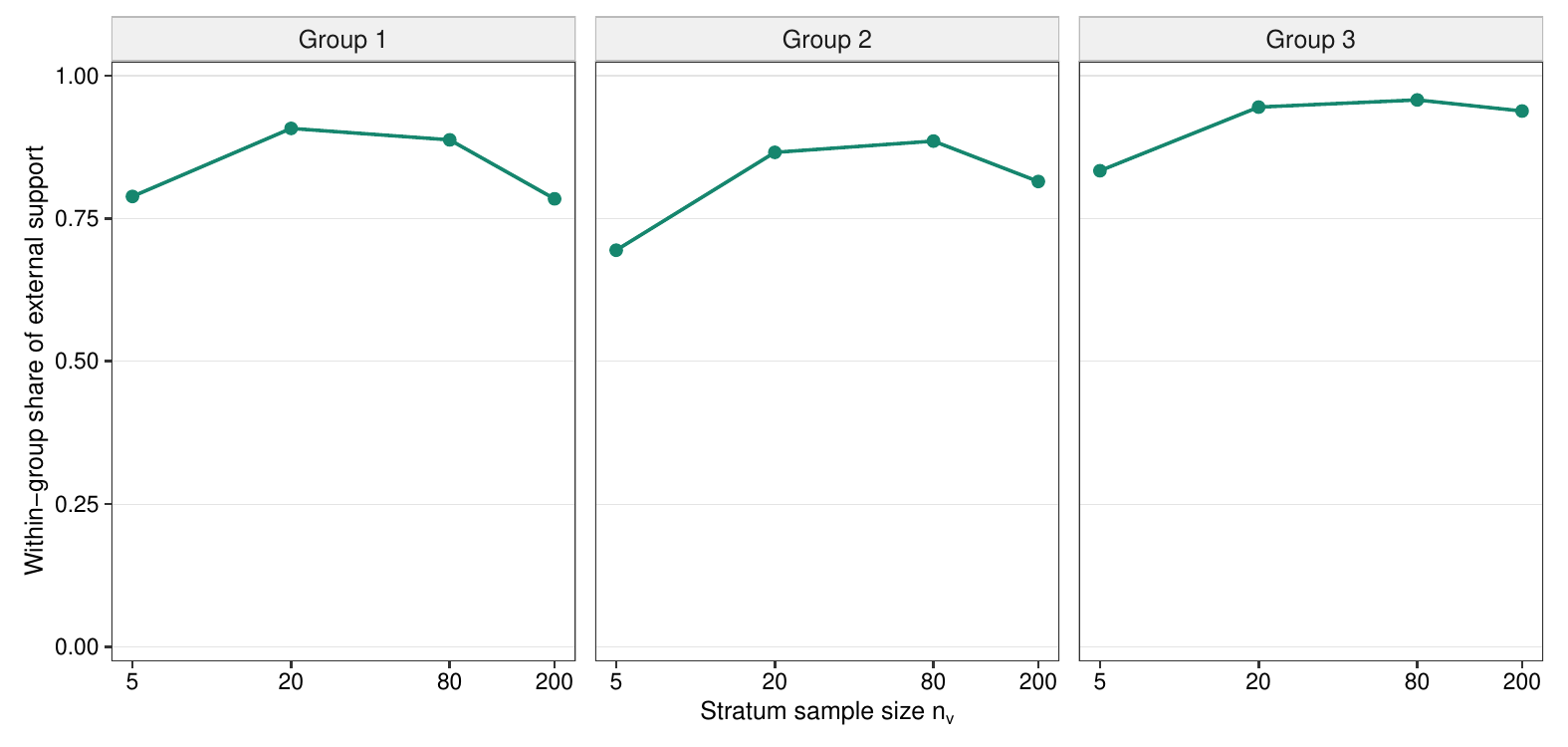}
\caption{Mean proportion of the LCM's external support that is associated with strata in the same distributional group, shown by distributional group and target-stratum sample size in the simulation with a known treatment effect function. External support excludes support attributed to the target stratum itself.}
\label{fig:known_g_share}
\end{figure}

Figures~\ref{fig:known_g_support} and~\ref{fig:known_g_share} show greater external support in smaller strata, much of it attributed to strata in the same distributional group.

\clearpage

\section{Additional Simulation Studies with a Known Treatment Effect Function}
\label{supp:known_g}

We conduct four additional simulation studies to examine the behavior of LCM under different forms of heterogeneity in stratum-specific covariate distributions. In all four studies, the four-dimensional conditional treatment effect function $g(w)$ and the LCM specifications are the same as in Section 4.1 of the main text. We use $L=12$ mixture components, a total Dirichlet concentration parameter of $\alpha=0.1$, 500 retained LCM posterior draws, and Gaussian quadrature with 30 nodes; HBB uses $M=100$. We evaluate the target-stratum ATE for $n_v\in\{5,20\}$ using 1,000 simulation replications per setting. When comparing different values of a design parameter, the underlying observations were coupled within each replicate, and the standardization of continuous covariates for LCM was held fixed across conditions.

\subsection{Addition of Incompatible Strata}
\label{supp:incompatible}

We investigate the effect of adding strata whose covariate distributions differ from that of the target stratum. The target stratum ($n_v=5$ or $20$) and one compatible stratum ($n=80$) share the distribution
\[
P_{\mathrm{T}}=P_{\mathrm{C}}=
0.80\,\mathrm{N}_4(\boldsymbol{\mu}_1,I_4)
+0.20\,\mathrm{N}_4(\boldsymbol{\mu}_2,I_4),
\]
where $\boldsymbol{\mu}_1=(-2,0,0,0)^\top$ and $\boldsymbol{\mu}_2=(0,0,0,0)^\top$. Each additional incompatible stratum contains 200 observations from
\[
P_{\mathrm{I}}=
0.20\,\mathrm{N}_4(\boldsymbol{\mu}_3,I_4)
+0.80\,\mathrm{N}_4(\boldsymbol{\mu}_4,I_4),
\]
where $\boldsymbol{\mu}_3=(2,0,0,0)^\top$ and $\boldsymbol{\mu}_4=(4,0,0,0)^\top$. We vary the number of incompatible strata over $J\in\{0,1,2,4,8\}$, holding the observations in the target and compatible strata fixed within each replicate. The Oracle-compatible benchmark shown in the figures applies BB to the pooled observations from the target and known-compatible strata, excluding incompatible strata.

\begin{figure}[htbp]
\centering
\includegraphics[width=0.9\textwidth]{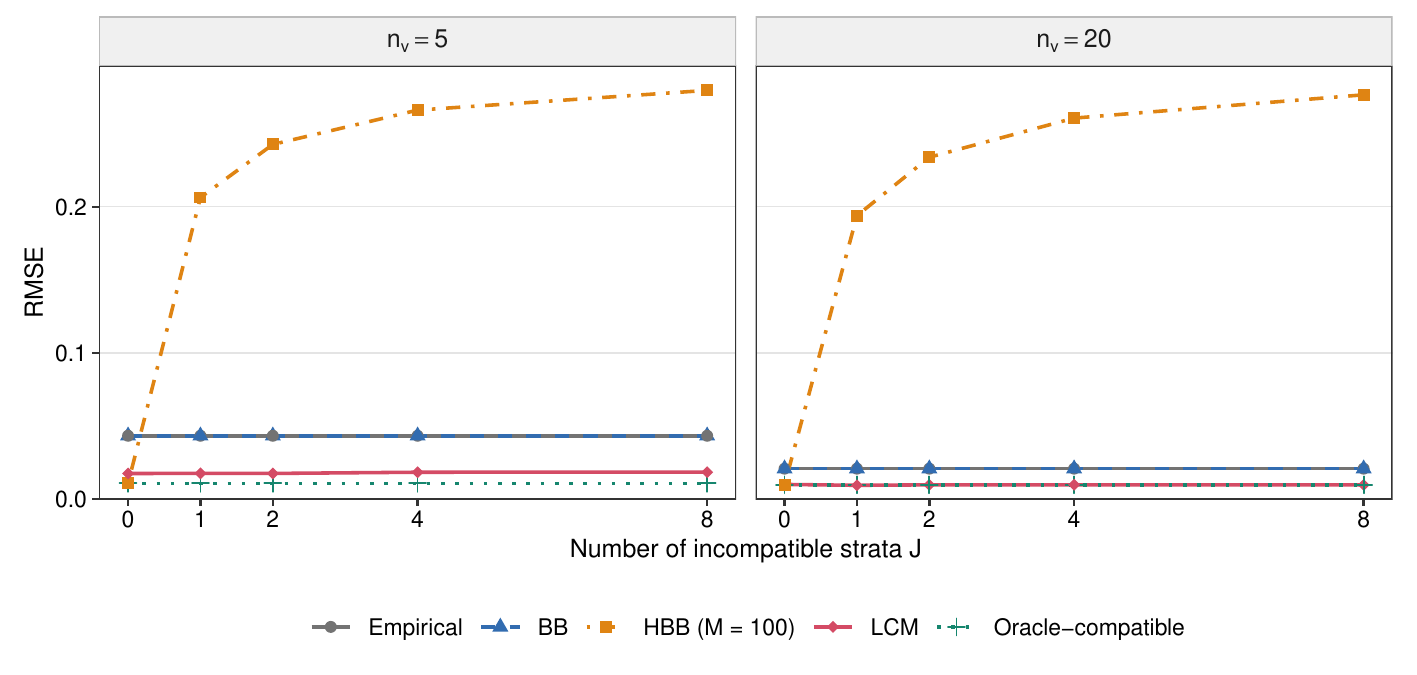}
\caption{RMSE of the estimated stratum-specific ATEs as the number $J$ of additional incompatible strata varies, for target-stratum sample sizes $n_v=5$ and $20$.}
\label{fig:supp_incompatible_rmse}
\end{figure}

\begin{figure}[htbp]
\centering
\includegraphics[width=0.9\textwidth]{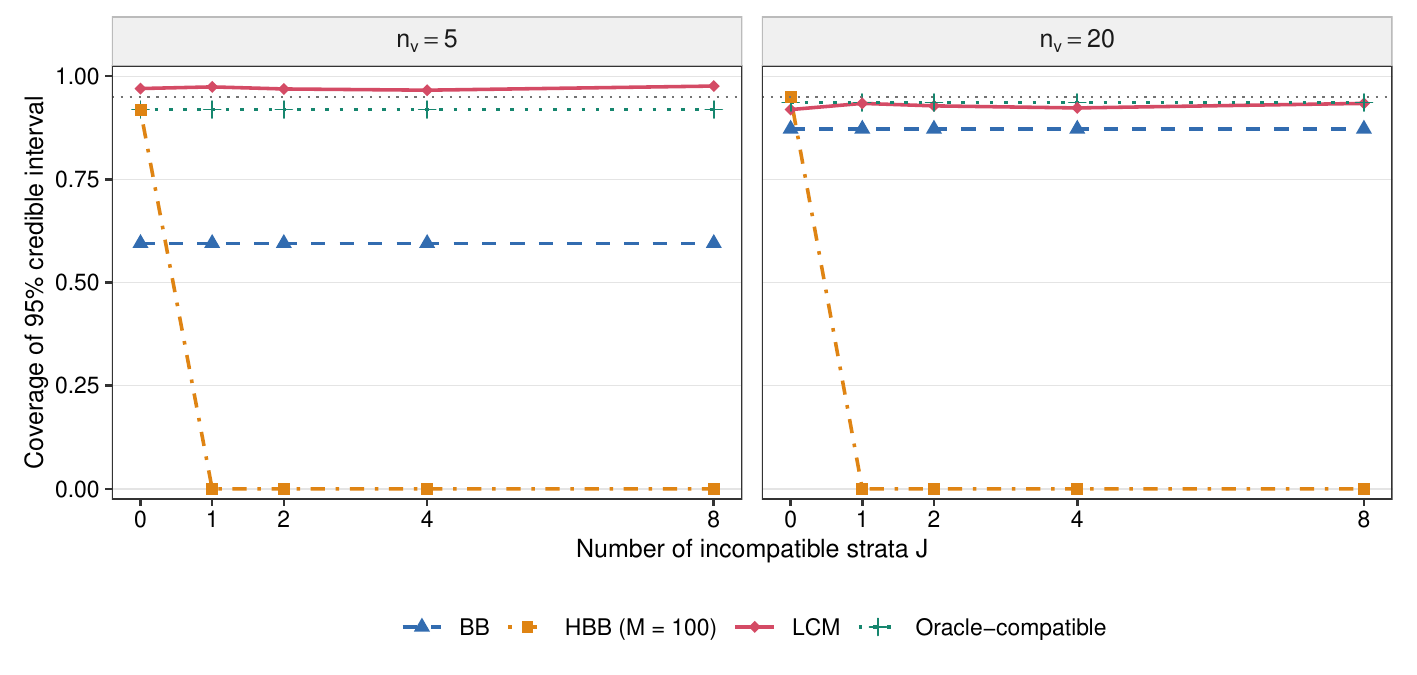}
\caption{Empirical coverage probabilities of nominal 95\% credible intervals as the number $J$ of additional incompatible strata varies, for target-stratum sample sizes $n_v=5$ and $20$. The dotted horizontal line denotes the nominal coverage level.}
\label{fig:supp_incompatible_coverage}
\end{figure}

Figures~\ref{fig:supp_incompatible_rmse} and~\ref{fig:supp_incompatible_coverage} show relatively stable LCM performance as incompatible strata are added, whereas HBB RMSE increases and coverage falls.

\subsection{Increasing Distributional Separation}
\label{supp:separation}

We next examine increasing separation between a target stratum ($n_v=5$ or $20$) and one source stratum ($n=200$). Let $\boldsymbol{e}_1=(1,0,0,0)^\top$. The target distribution is
\[
P_{\mathrm{T}}=0.80\,\mathrm{N}_4(-2\boldsymbol{e}_1,I_4)
+0.20\,\mathrm{N}_4(\boldsymbol{0},I_4),
\]
and the source distribution is
\[
P_{\mathrm{S}}(\delta)=
0.80\,\mathrm{N}_4((-2+\delta)\boldsymbol{e}_1,I_4)
+0.20\,\mathrm{N}_4(\delta\boldsymbol{e}_1,I_4).
\]
We set $\delta\in\{0,1,2,4\}$. Within each replicate, the target observations and the source observations before translation are held fixed, so only the first covariate of the source stratum changes with $\delta$.

\begin{figure}[htbp]
\centering
\includegraphics[width=0.9\textwidth]{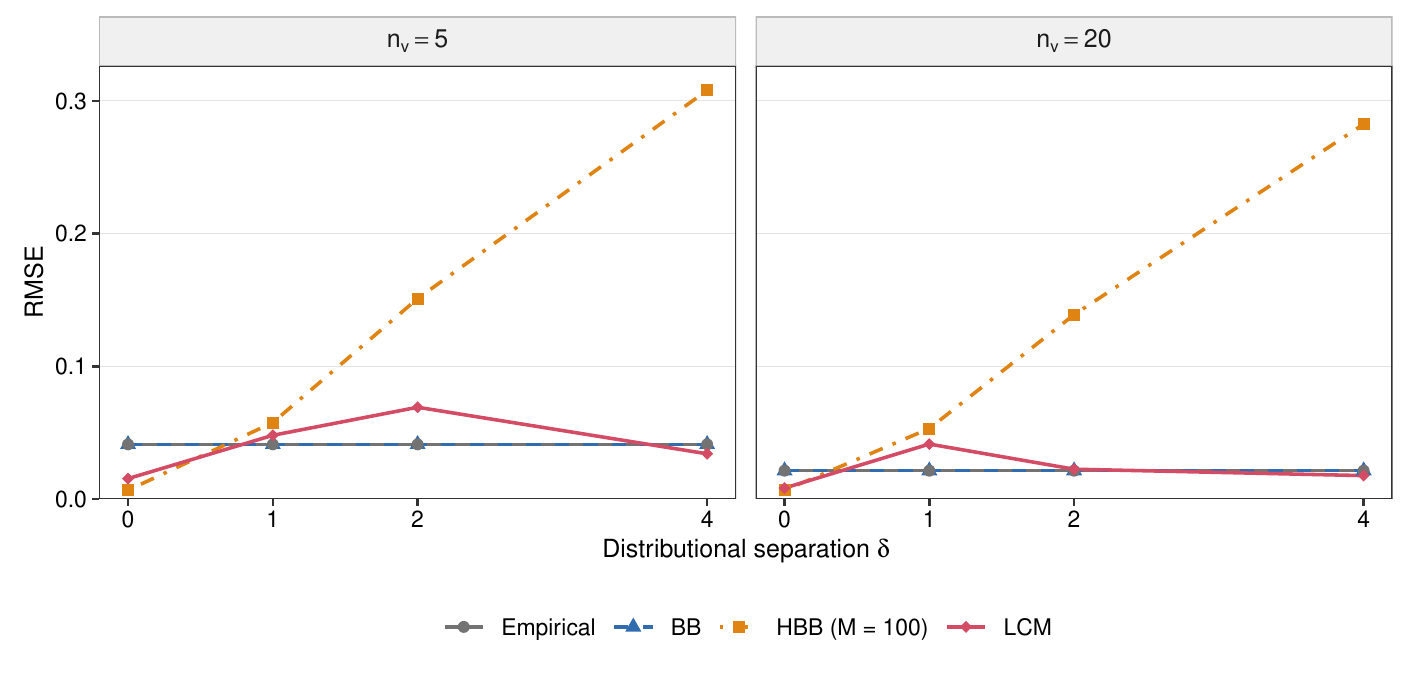}
\caption{RMSE of the estimated stratum-specific ATEs as the distributional separation parameter $\delta$ increases, for target-stratum sample sizes $n_v=5$ and $20$.}
\label{fig:supp_separation_rmse}
\end{figure}

\begin{figure}[htbp]
\centering
\includegraphics[width=0.9\textwidth]{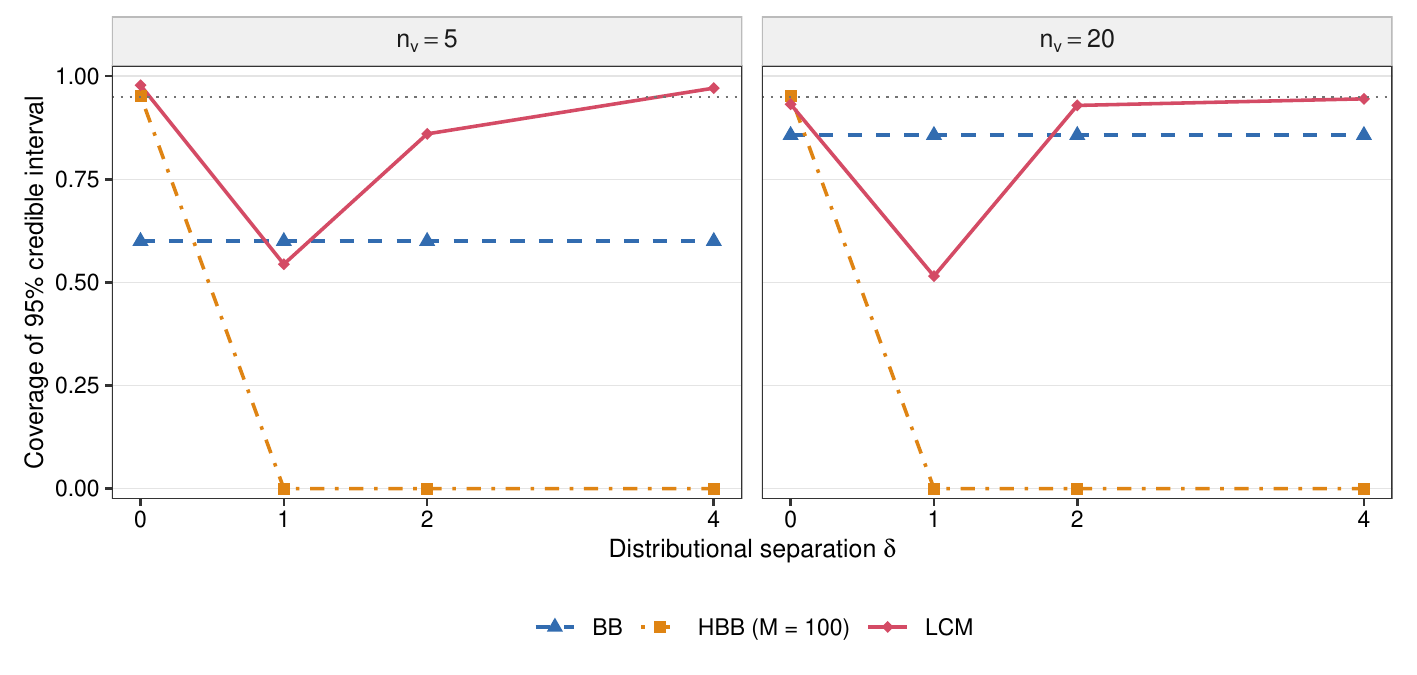}
\caption{Empirical coverage probabilities of nominal 95\% credible intervals as the distributional separation parameter $\delta$ increases, for target-stratum sample sizes $n_v=5$ and $20$. The dotted horizontal line denotes the nominal coverage level.}
\label{fig:supp_separation_coverage}
\end{figure}

Figures~\ref{fig:supp_separation_rmse} and~\ref{fig:supp_separation_coverage} show non-monotone LCM performance: its RMSE can exceed that of BB at intermediate separation, and coverage is below nominal in some settings.

\clearpage

\subsection{Smoothly Varying Distributions under Model Misspecification}
\label{supp:misspecification}

We consider 15 strata indexed by $t\in\{-3.5,-3.0,\ldots,3.5\}$, with covariate distributions that vary smoothly in both their means and covariance structures:
\[
W\mid t\sim\mathrm{N}_4\bigl(\boldsymbol{\mu}(t),\Sigma(t)\bigr),
\qquad \Sigma(t)=A(t)A(t)^\top,
\]
where
\[
\boldsymbol{\mu}(t)=
\begin{pmatrix}0.80t\\0.60\sin(t)\\0.25t\\-0.30\cos(t)\end{pmatrix},
\qquad
A(t)=
\begin{pmatrix}
0.90 & 0 & 0 & 0\\
0.30\tanh(t/1.5) & 0.85 & 0 & 0\\
0.15 & 0.20\sin(t) & 0.90 & 0\\
0 & 0.15 & 0.20\cos(t) & 0.80
\end{pmatrix}.
\]
The target stratum is $t=1.5$, with $n_v\in\{5,20\}$; each of the other 14 strata contains 80 observations. Unlike the true full-covariance Gaussian distributions, the fitted LCM uses a finite mixture of shared diagonal-Gaussian components. Thus this experiment examines the approximation of smoothly changing correlated distributions under the fitted component specification.

\begin{figure}[htbp]
\centering
\includegraphics[width=0.9\textwidth]{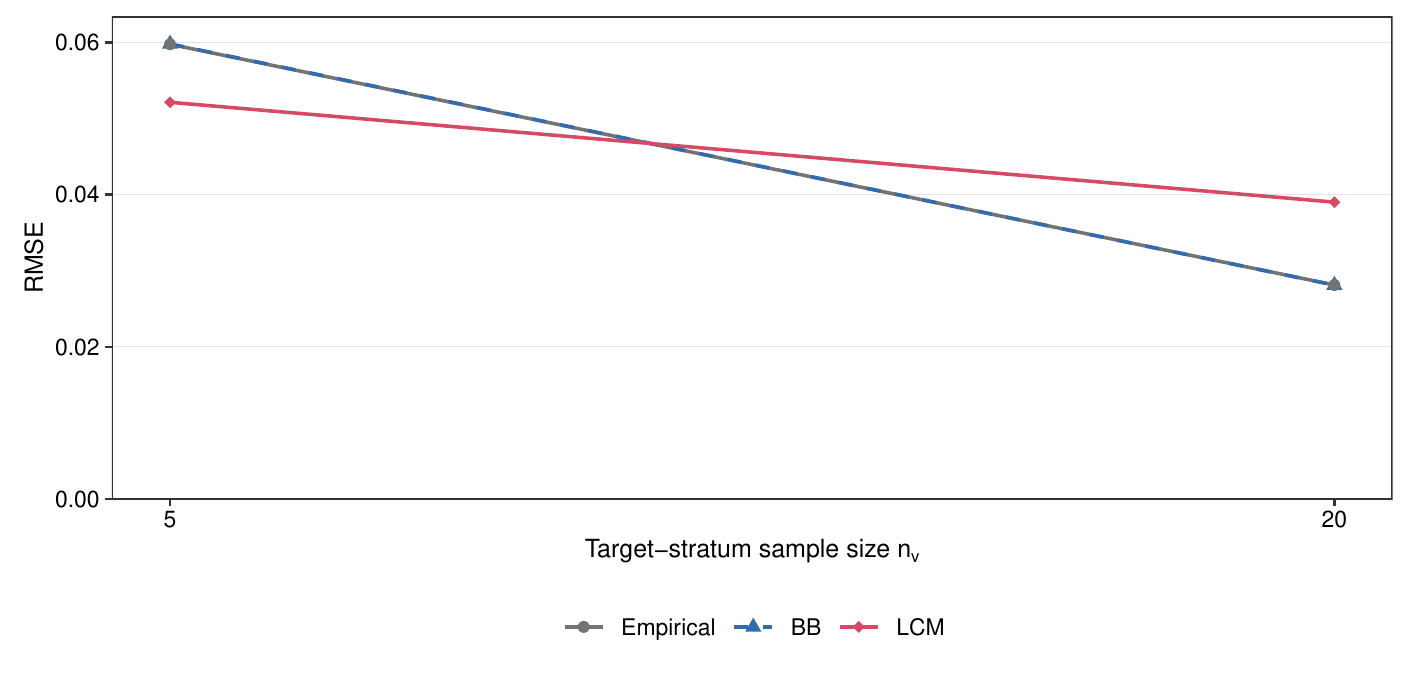}
\caption{RMSE of the estimated stratum-specific ATEs under smoothly varying covariate distributions with model misspecification, for target-stratum sample sizes $n_v=5$ and $20$. The focused comparison displays the empirical, BB, and LCM methods.}
\label{fig:supp_misspecification_rmse}
\end{figure}

\begin{figure}[htbp]
\centering
\includegraphics[width=0.9\textwidth]{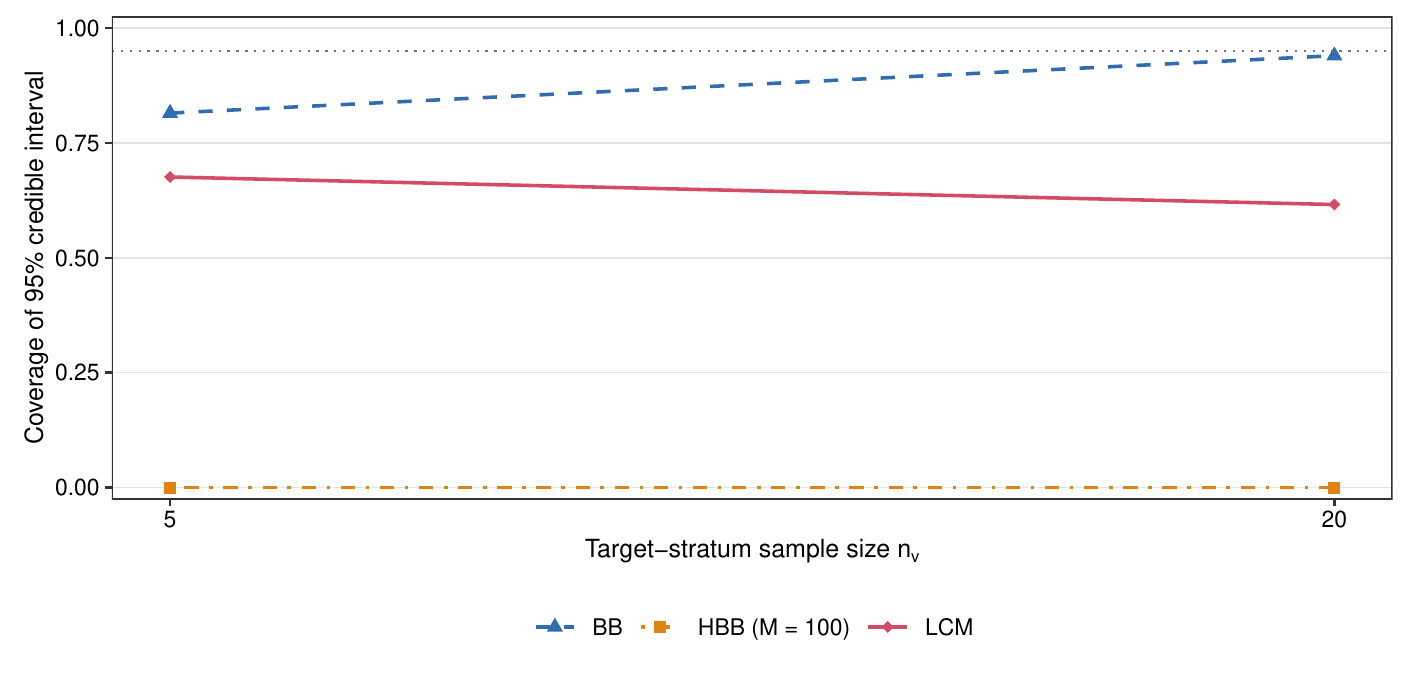}
\caption{Empirical coverage probabilities of nominal 95\% credible intervals under smoothly varying covariate distributions with model misspecification, for target-stratum sample sizes $n_v=5$ and $20$. The dotted horizontal line denotes the nominal coverage level.}
\label{fig:supp_misspecification_coverage}
\end{figure}

Figures~\ref{fig:supp_misspecification_rmse} and~\ref{fig:supp_misspecification_coverage} show an RMSE advantage for LCM over BB at $n_v=5$, but not at $n_v=20$, together with below-nominal coverage.

\clearpage

\subsection{Partial Overlap with Tail Heterogeneity}
\label{supp:tail}

Finally, we investigate two strata that share a Gaussian core but differ in an upper-tail component. The target stratum ($n_v=5$ or $20$) follows
\[
P_{\mathrm{T}}=\mathrm{N}_4(\boldsymbol{0},I_4),
\]
whereas the source stratum ($n=200$) follows
\[
P_{\mathrm{S}}(q)=(1-q)\,\mathrm{N}_4(\boldsymbol{0},I_4)
+q\,\mathrm{N}_4(4\boldsymbol{e}_1,I_4),
\qquad \boldsymbol{e}_1=(1,0,0,0)^\top.
\]
We vary the source-specific tail-component proportion over $q\in\{0,0.02,0.05,0.10,0.20\}$. Within each replicate, the target and source-core observations remain fixed across $q$, while source observations are assigned to the tail component according to a shared set of latent uniform draws. The Oracle-core benchmark shown in the figures applies BB to the target observations and source observations known to originate from the common core, using latent component membership unavailable in practice.

\begin{figure}[htbp]
\centering
\includegraphics[width=0.9\textwidth]{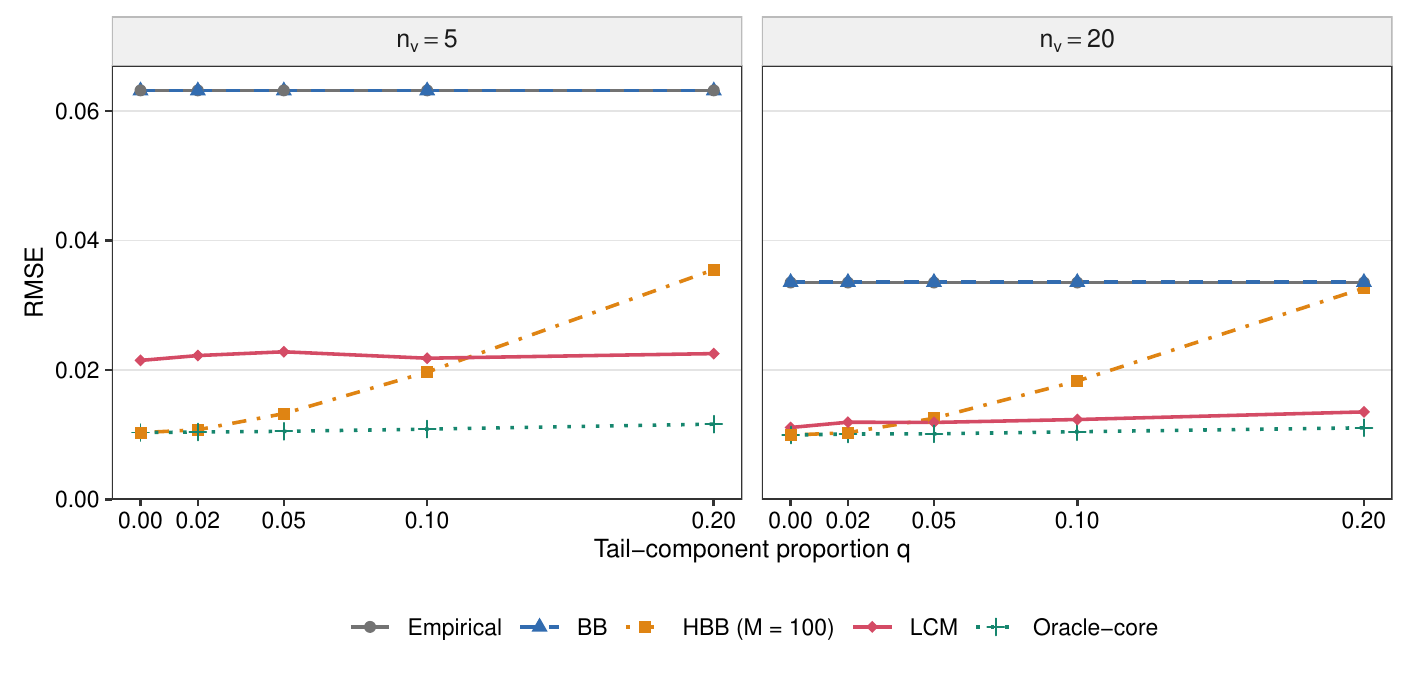}
\caption{RMSE of the estimated stratum-specific ATEs as the source-specific tail-component proportion $q$ increases, for target-stratum sample sizes $n_v=5$ and $20$.}
\label{fig:supp_tail_rmse}
\end{figure}

\begin{figure}[htbp]
\centering
\includegraphics[width=0.9\textwidth]{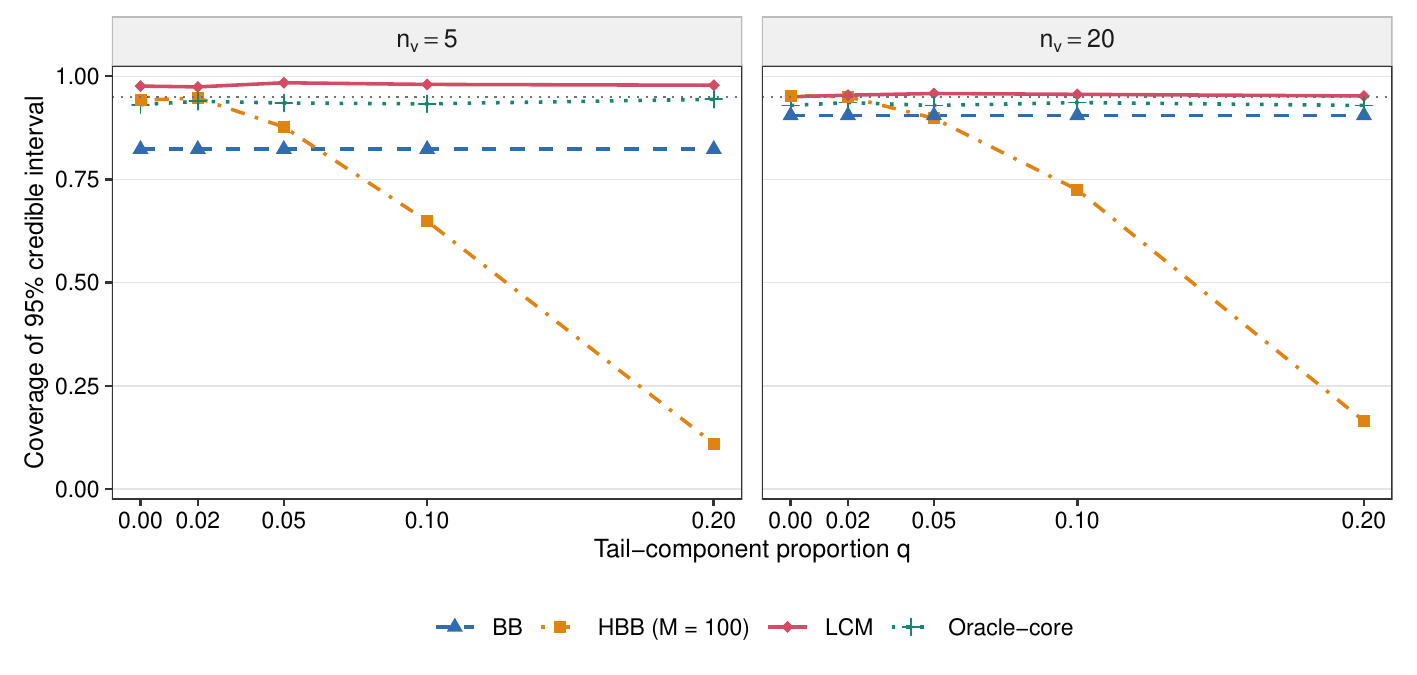}
\caption{Empirical coverage probabilities of nominal 95\% credible intervals as the source-specific tail-component proportion $q$ increases, for target-stratum sample sizes $n_v=5$ and $20$. The dotted horizontal line denotes the nominal coverage level.}
\label{fig:supp_tail_coverage}
\end{figure}

Figures~\ref{fig:supp_tail_rmse} and~\ref{fig:supp_tail_coverage} show relatively stable LCM RMSE and coverage as the tail proportion increases, whereas HBB becomes less accurate.

\clearpage

\section{Additional Results for the Simulation with an Estimated Outcome Regression Model}
\label{supp:full_causal}

We provide additional results for the simulation with Bayesian logistic outcome regression described in Section 4.2 of the main text, focusing on credible interval widths, the discrepancy from the oracle-distribution benchmark, and the information-borrowing behavior of the LCM. All results are based on 1,000 simulation replications and the same outcome-regression posterior draws across the competing standardization methods.

\begin{figure}[htbp]
\centering
\includegraphics[width=\textwidth]{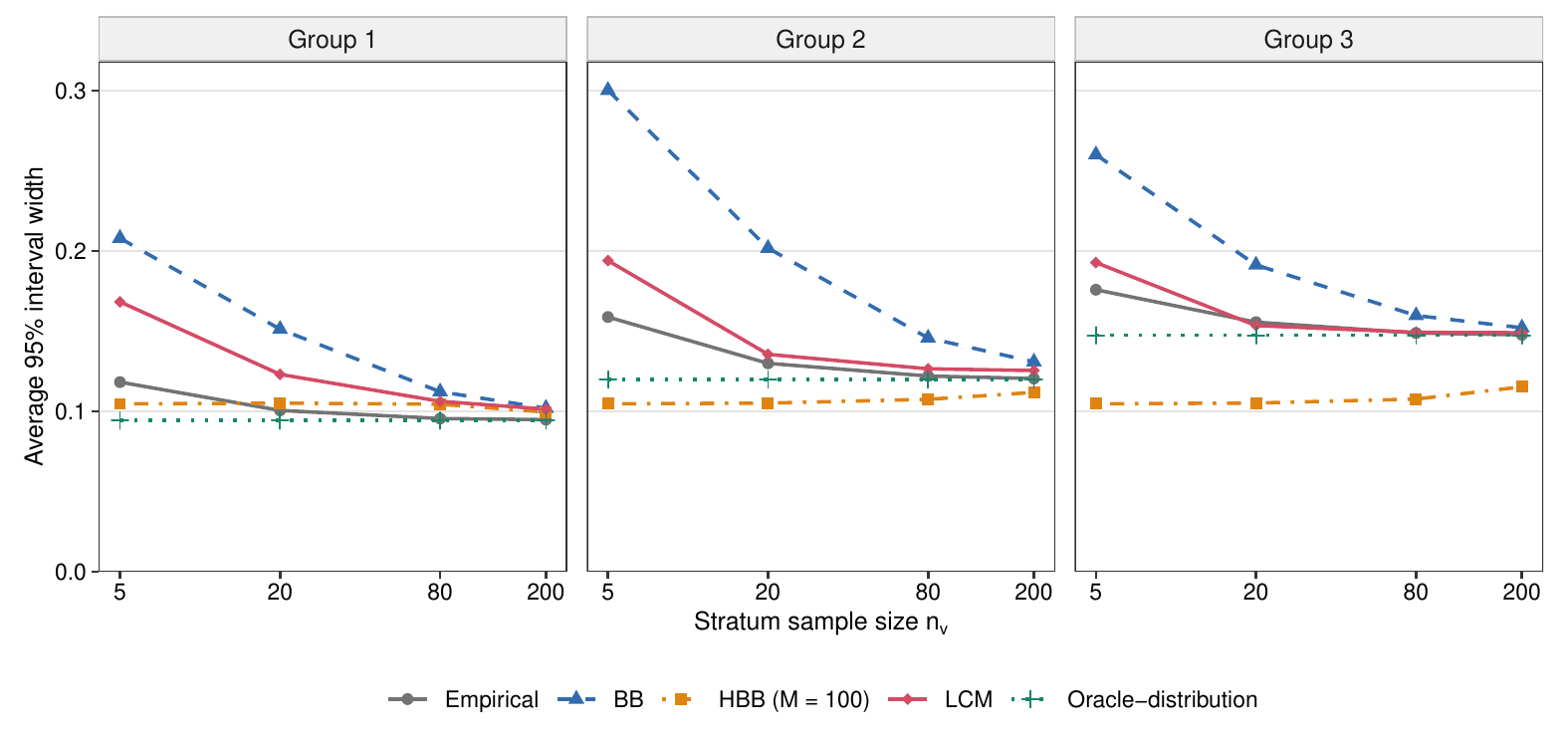}
\caption{Average width of nominal 95\% credible intervals in the simulation with Bayesian logistic outcome regression across distributional groups and stratum sample sizes.}
\label{fig:supp_full_width}
\end{figure}

Figure~\ref{fig:supp_full_width} shows that BB intervals widen as strata become smaller, while LCM generally yields shorter intervals than BB. The narrow HBB intervals in Groups 1 and 3 accompany substantial undercoverage.

\begin{figure}[htbp]
\centering
\includegraphics[width=\textwidth]{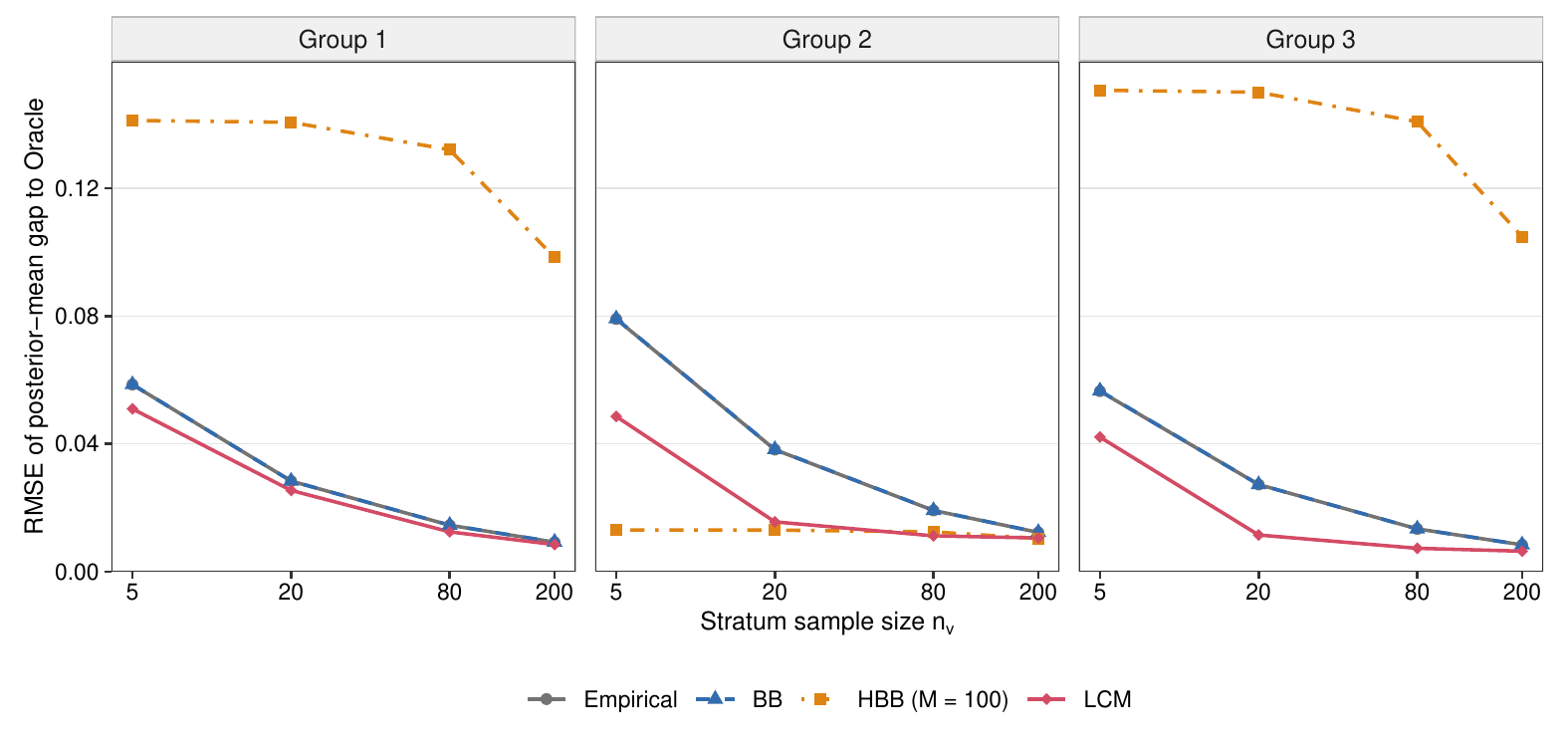}
\caption{RMSE of the replicate-wise difference between each method's
posterior mean stratum-specific ATE and the corresponding posterior mean
under the oracle-distribution benchmark in the simulation with Bayesian logistic outcome regression.}
\label{fig:supp_full_gap}
\end{figure}

Figure~\ref{fig:supp_full_gap} shows the RMSE of posterior-mean differences from the oracle-distribution benchmark, using the same outcome-model draws. In sparse strata, LCM generally has a smaller oracle-gap RMSE than Empirical and BB, whereas HBB exhibits larger discrepancies in Groups 1 and 3.

\begin{figure}[htbp]
\centering
\includegraphics[width=\textwidth]{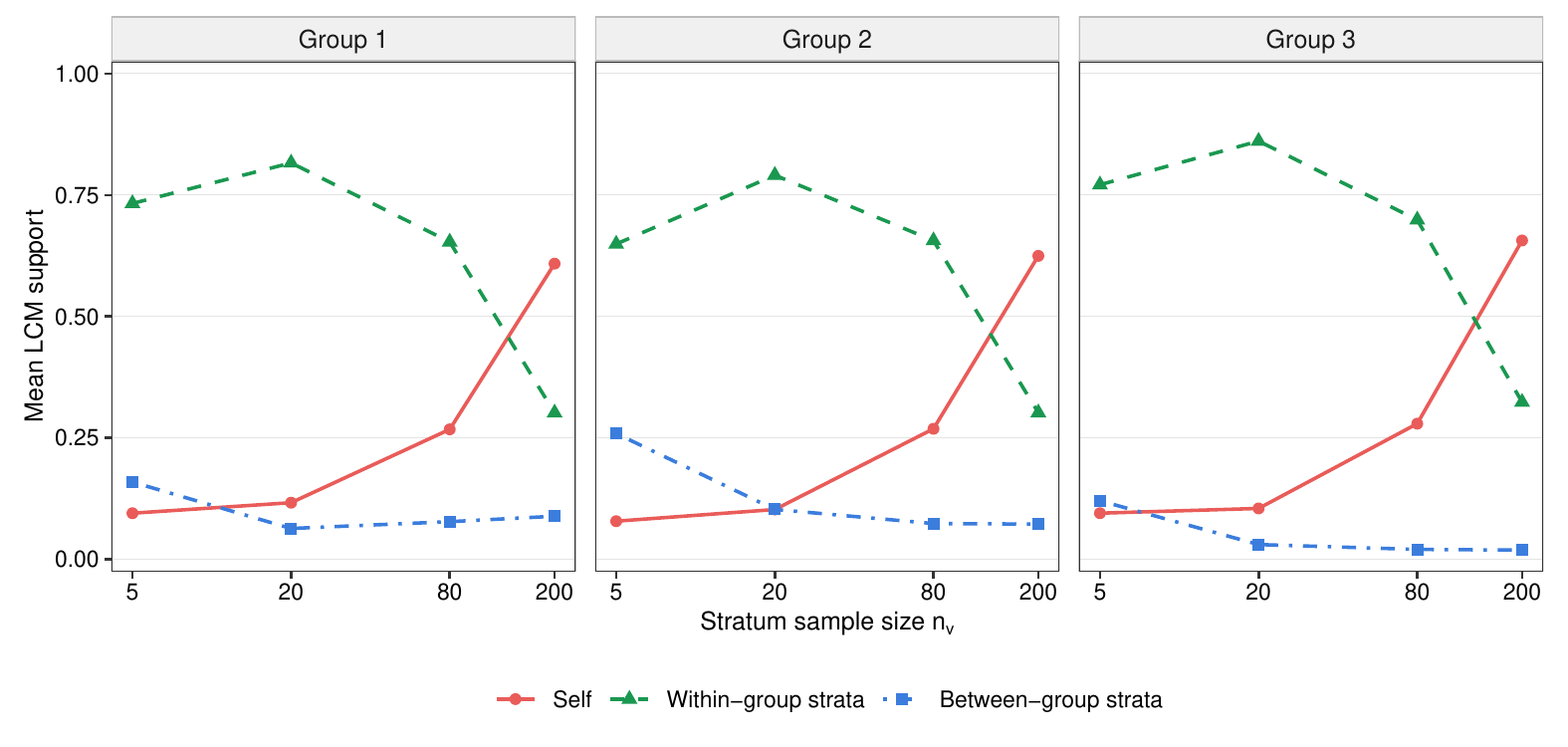}
\caption{Mean LCM support associated with the target stratum (self),
other strata in the same distributional group, and strata in different
distributional groups. The small amount of posterior mass assigned to
empty components is not shown.}
\label{fig:supp_full_support}
\end{figure}

\begin{figure}[htbp]
\centering
\includegraphics[width=\textwidth]{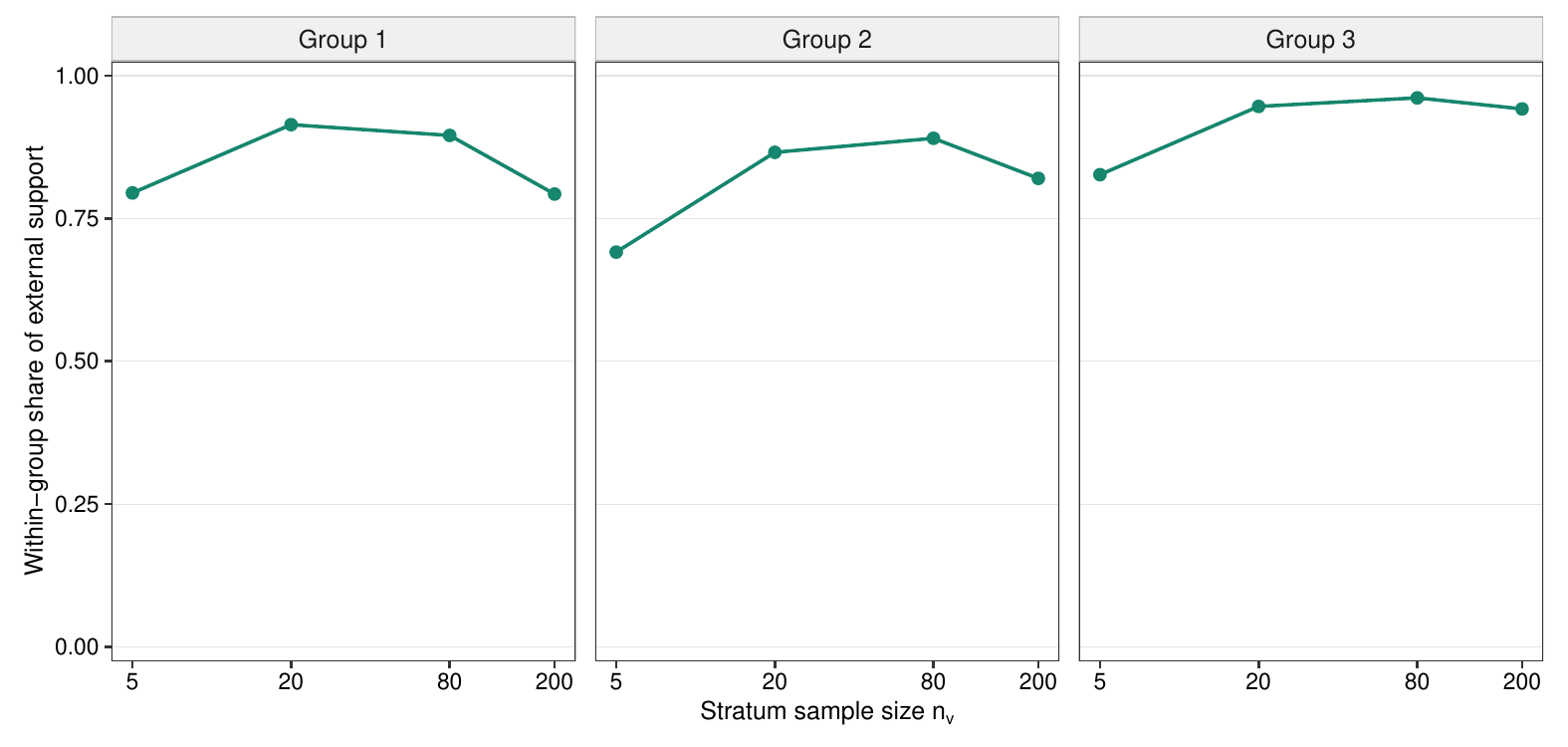}
\caption{Mean proportion of the LCM's external support associated with
strata in the same distributional group in the simulation with Bayesian logistic outcome regression.}
\label{fig:supp_full_share}
\end{figure}

Figures~\ref{fig:supp_full_support} and~\ref{fig:supp_full_share} show increasing external support in smaller strata. Much of it is attributed to the same distributional group, although less so in Group 2 at $n_v=5$.

\clearpage

\section{Additional Results for the BART Outcome Regression Simulation}
\label{supp:bart}

We provide additional results for the simulation in which Bayesian additive regression trees (BART) are used to estimate the outcome regression functions. As in the simulation with Bayesian logistic outcome regression, the covariate distributions, treatment assignment mechanism, and outcome-generating model are held fixed. The additional results focus on credible interval widths, differences from the oracle-distribution benchmark, and the information-borrowing behavior of the LCM. All summaries are based on 1,000 simulation replications.

\begin{figure}[htbp]
\centering
\includegraphics[width=\textwidth]{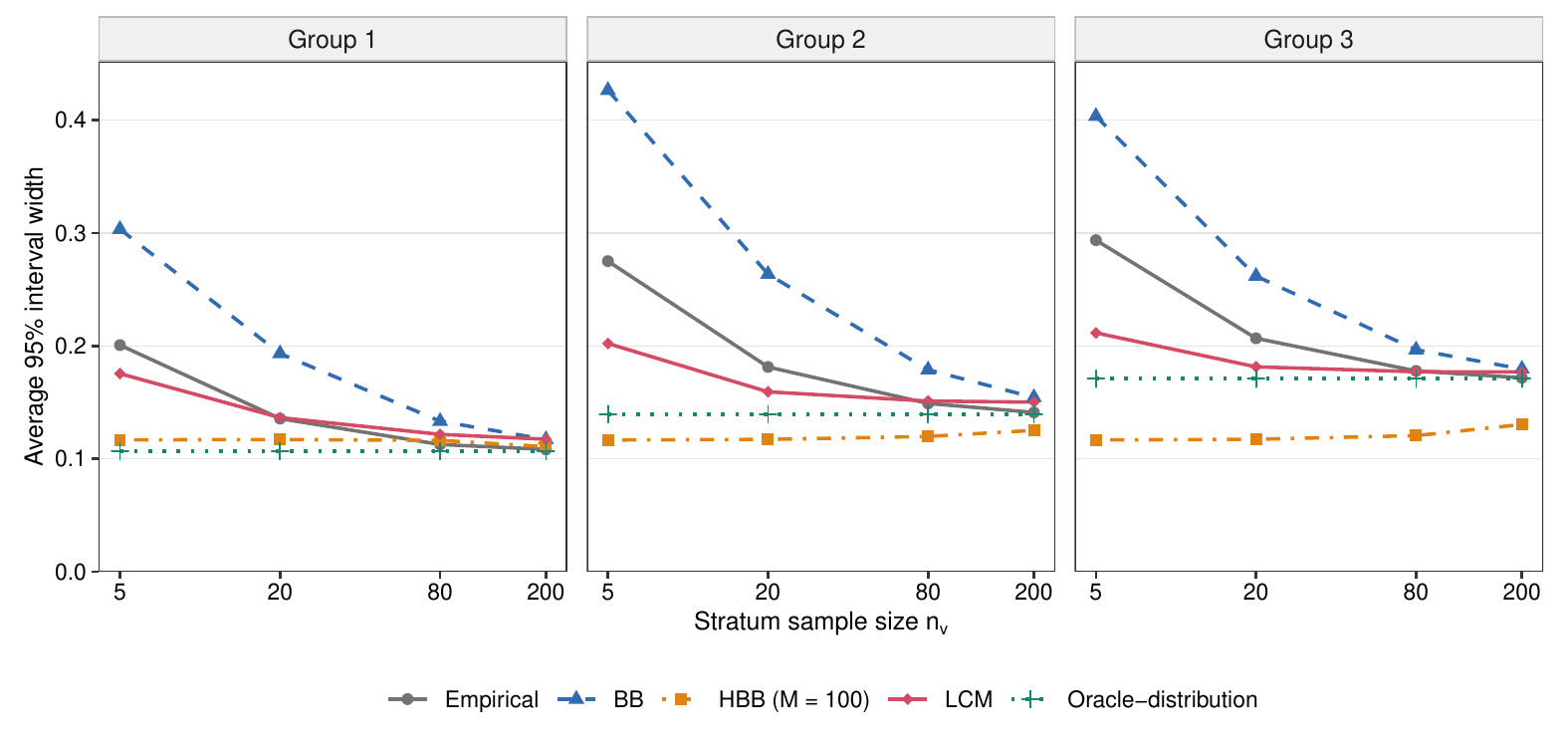}
\caption{Average widths of nominal 95\% credible intervals in the simulation using BART outcome regression, shown by distributional group and stratum sample size.}
\label{fig:supp_bart_width}
\end{figure}

Figure~\ref{fig:supp_bart_width} shows shorter LCM intervals than BB intervals in the sparsest strata of all three groups. Narrower intervals do not necessarily imply better coverage, as shown in the main text.

\begin{figure}[htbp]
\centering
\includegraphics[width=\textwidth]{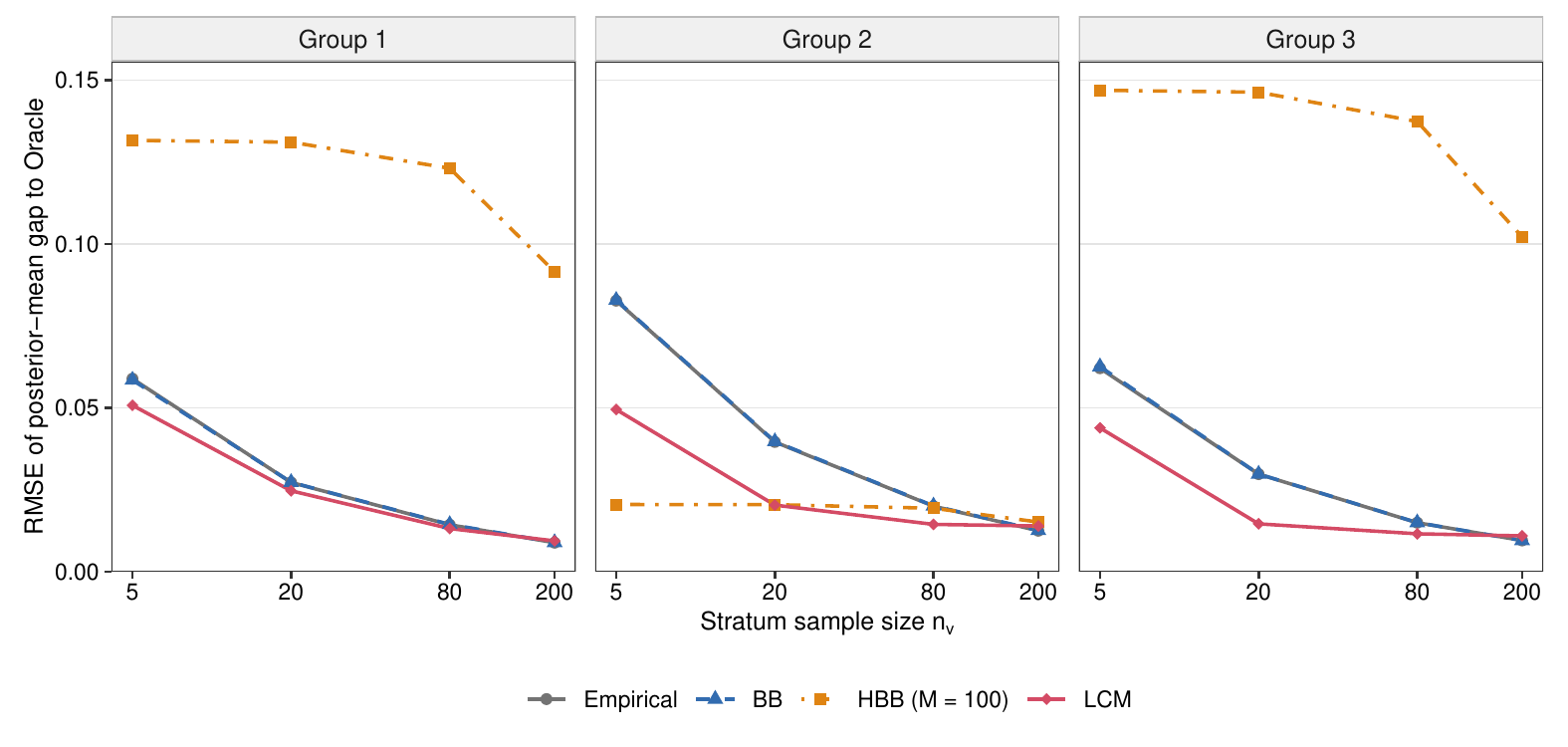}
\caption{RMSE of the replicate-wise difference between each method's posterior mean stratum-specific ATE and the corresponding posterior mean under the oracle-distribution benchmark, using BART outcome regression.}
\label{fig:supp_bart_oracle_gap}
\end{figure}

Figure~\ref{fig:supp_bart_oracle_gap} compares posterior-mean ATEs with the oracle-distribution benchmark, which uses the true covariate distribution and the same BART posterior draws. LCM has a smaller oracle-gap RMSE than Empirical and BB in the sparsest strata, while HBB performs less favorably in Groups 1 and 3.

\begin{figure}[htbp]
\centering
\includegraphics[width=\textwidth]{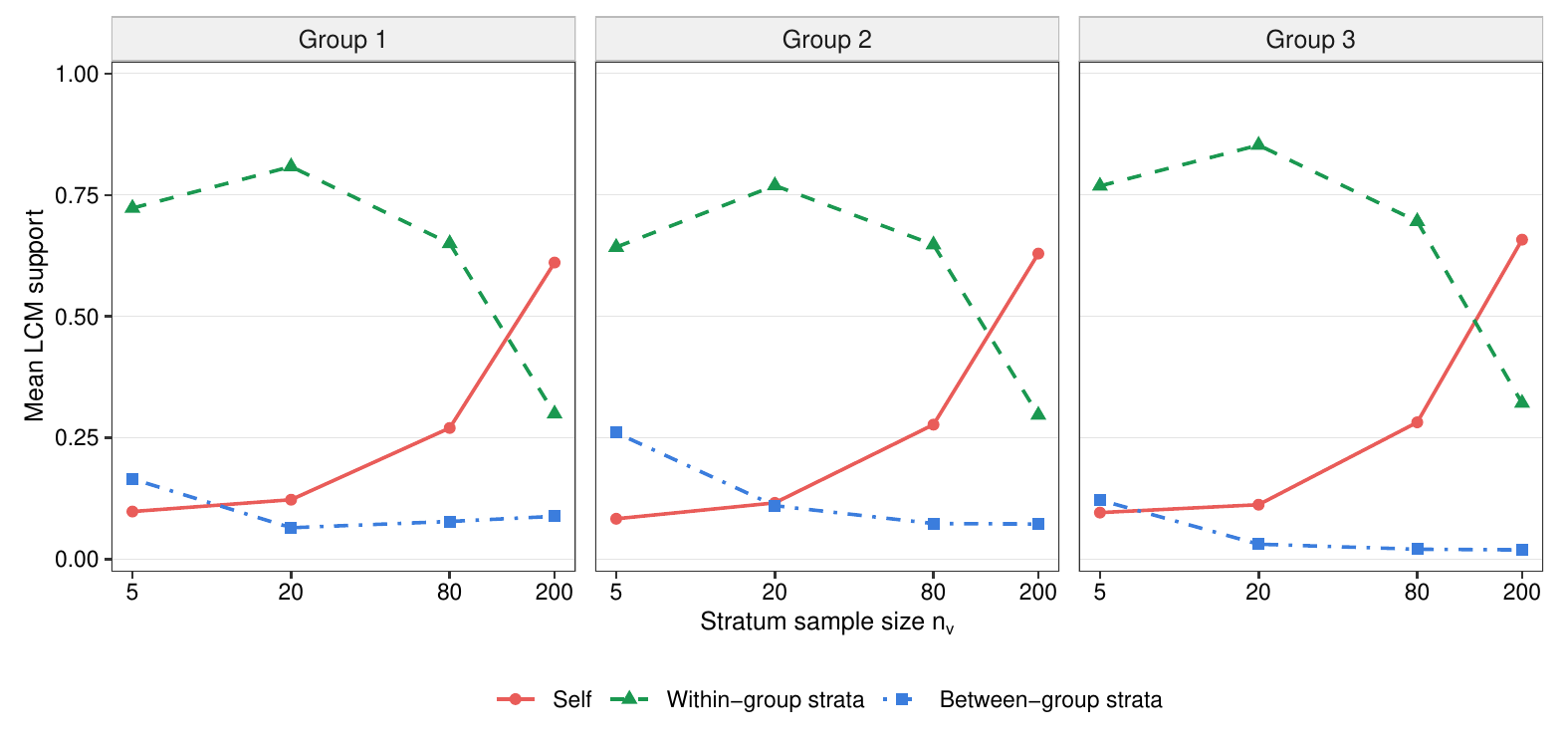}
\caption{Mean LCM support associated with the target stratum (self), other strata in the same distributional group, and strata in different distributional groups in the simulation using BART outcome regression. The small posterior mass assigned to empty mixture components is not displayed.}
\label{fig:supp_bart_support}
\end{figure}

\begin{figure}[htbp]
\centering
\includegraphics[width=\textwidth]{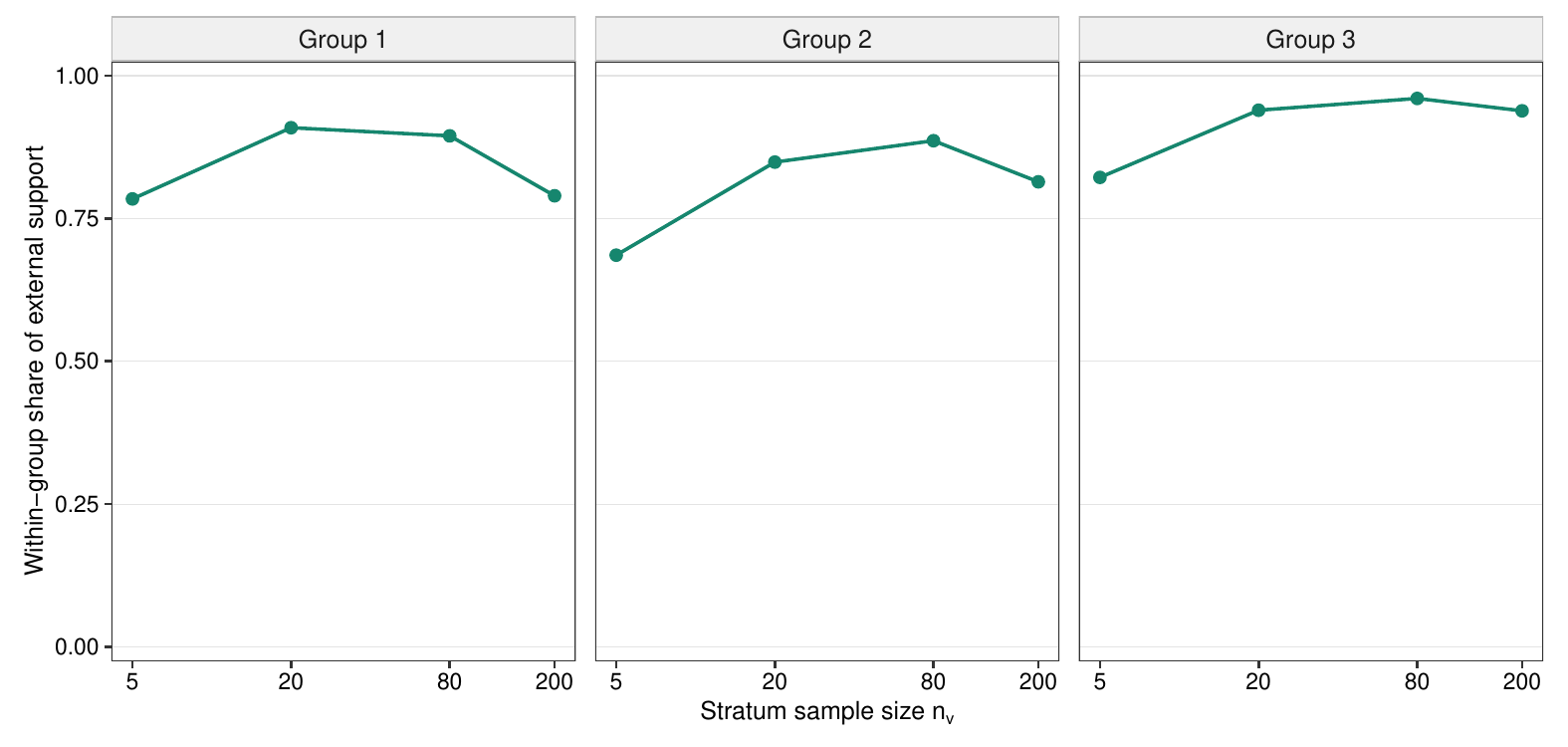}
\caption{Mean proportion of the LCM's external support associated with strata in the same distributional group in the simulation using BART outcome regression. External support excludes support attributed to the target stratum itself.}
\label{fig:supp_bart_within_group_share}
\end{figure}

Figures~\ref{fig:supp_bart_support} and~\ref{fig:supp_bart_within_group_share} show increasing external support in smaller strata, mostly attributed to strata in the same distributional group. This pattern is similar to that under Bayesian logistic outcome regression.

\clearpage

\section{Additional Results for the RHC Case Study}
\label{supp:rhc15}

\paragraph{Treatment-specific BART outcome regression.}
As a sensitivity analysis to the outcome-regression specification, separate logit BART models were fitted to RHC-treated and untreated patients using the same covariates and stratum indicators as in the primary analysis. Each model used 500 trees, 2,000 burn-in iterations, and 5,000 retained posterior draws (keeping every fifth draw). Empirical, BB, HBB, and LCM standardization were applied to the resulting draws. For LCM, 50 distinct posterior draws of the covariate distribution were paired with the BART outcome draws, with 250 Monte Carlo covariate samples per distinct LCM draw and stratum.

\begin{figure}[htbp]
\centering
\includegraphics[width=\textwidth]{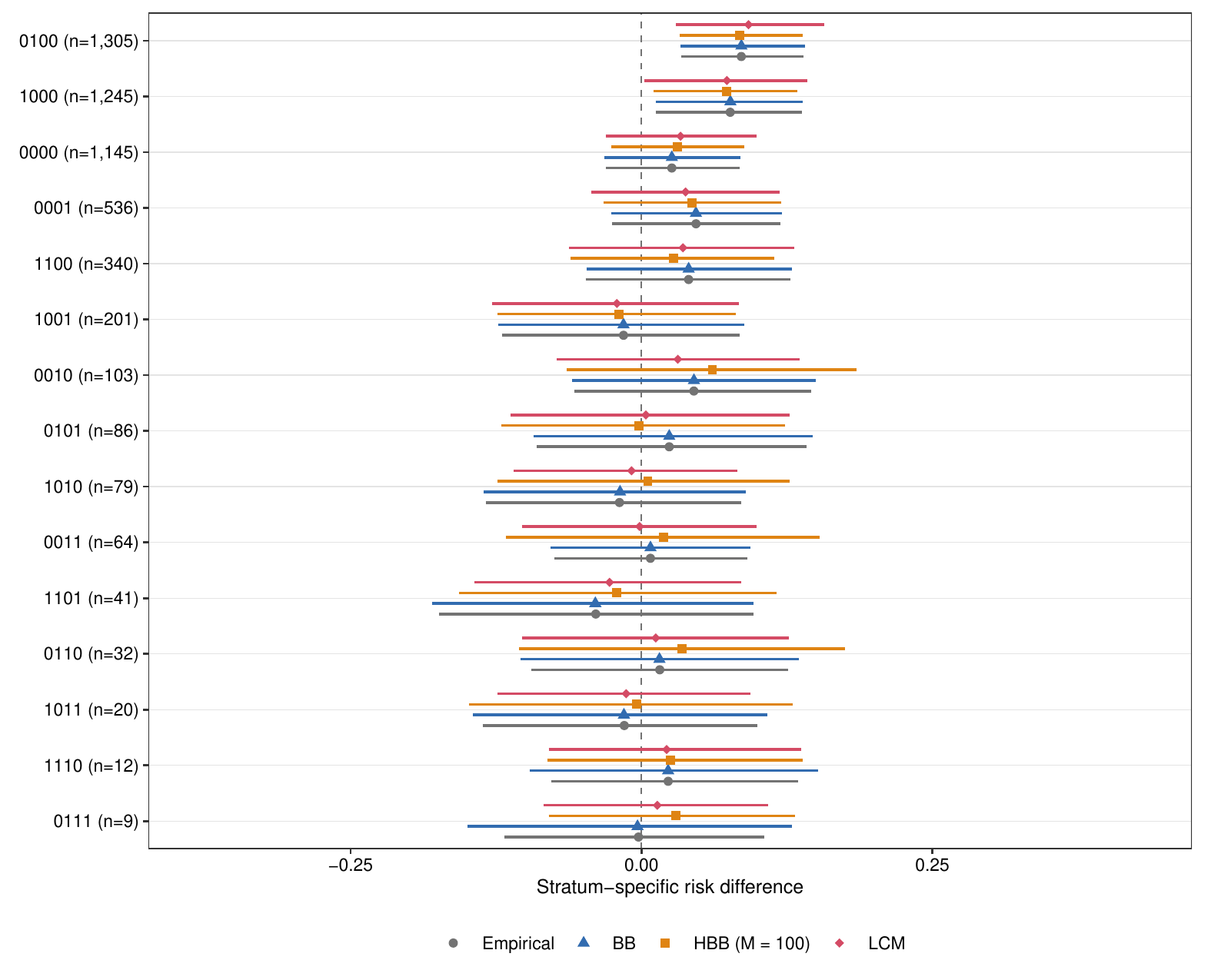}
\caption{Posterior means and 95\% credible intervals of stratum-specific mortality risk differences under treatment-specific BART outcome regression. Results are shown for the Empirical, BB, HBB, and LCM methods. The four-digit stratum labels indicate respiratory, cardiovascular, hematologic, and sepsis indicators, with sample sizes in parentheses. The dashed vertical line denotes zero.}
\label{fig:supp_rhc15_bart_hte}
\end{figure}

Figure~\ref{fig:supp_rhc15_bart_hte} shows that, under all four standardization methods, 95\% credible intervals exclude zero only in the respiratory-only and cardiovascular-only strata, as in the primary analysis. The corresponding LCM estimates are 0.073 (0.002, 0.143) and 0.092 (0.030, 0.157). Estimates differ between outcome models in some strata, particularly smaller ones.

\begin{figure}[htbp]
\centering
\includegraphics[width=.9\textwidth]{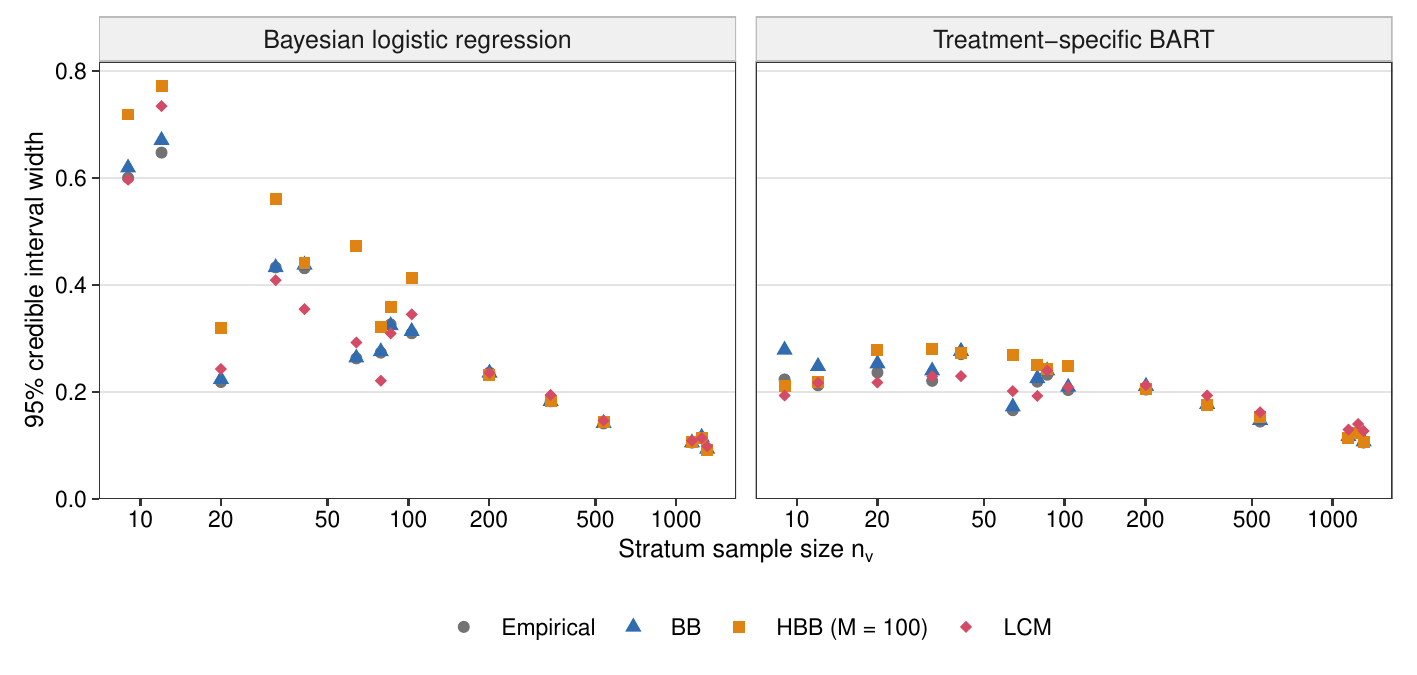}
\caption{Widths of the 95\% credible intervals for stratum-specific mortality risk differences against stratum sample size, under Bayesian logistic outcome regression (left) and treatment-specific BART (right). The horizontal axis uses a logarithmic scale.}
\label{fig:supp_rhc15_width}
\end{figure}

\paragraph{Credible interval widths.}
Figure~\ref{fig:supp_rhc15_width} shows generally wider credible intervals in smaller strata, although this tendency is less pronounced under BART than under Bayesian logistic outcome regression.
As in the primary analysis, LCM yielded narrower credible intervals than HBB in all eight strata with fewer than 100 patients.
Compared with BB, LCM yielded narrower credible intervals in six of these eight strata and in seven of the 15 strata overall.

\begin{figure}[htbp]
\centering
\includegraphics[width=.78\textwidth]{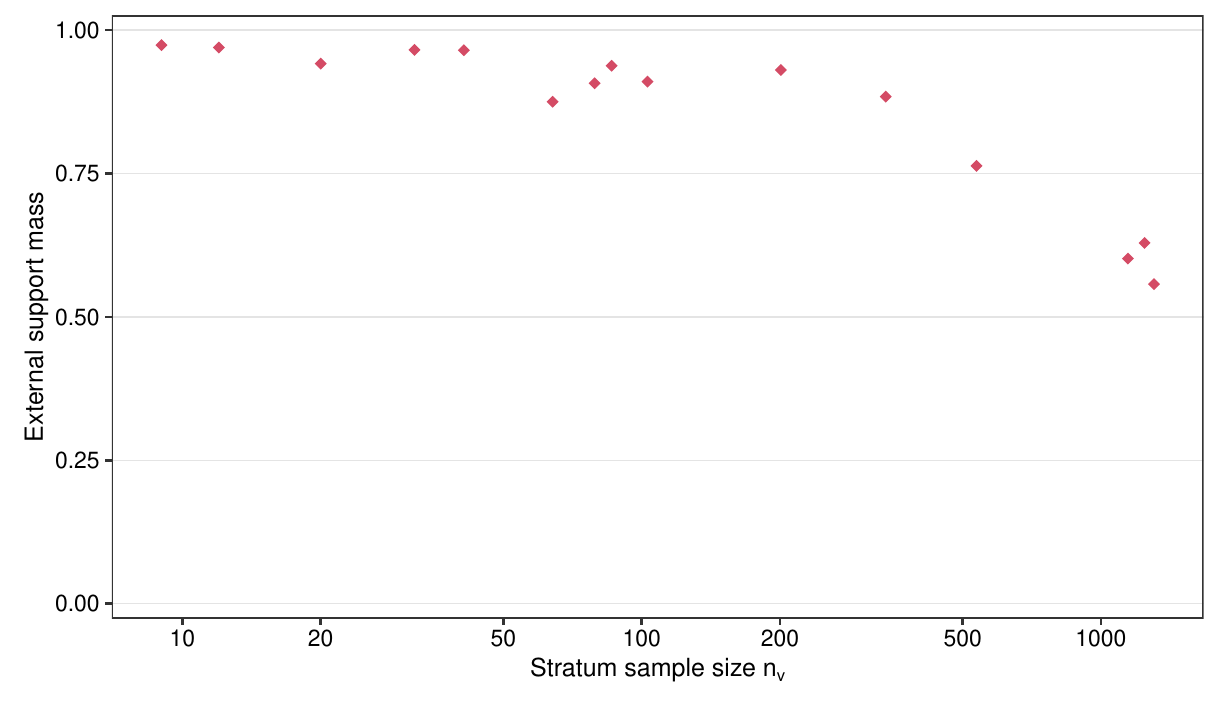}
\caption{Posterior mean external LCM support (off-diagonal support-matrix mass) against stratum sample size. Each point represents one stratum; the horizontal axis is logarithmic.}
\label{fig:supp_rhc15_external}
\end{figure}

\begin{figure}[htbp]
\centering
\includegraphics[width=.8\textwidth]{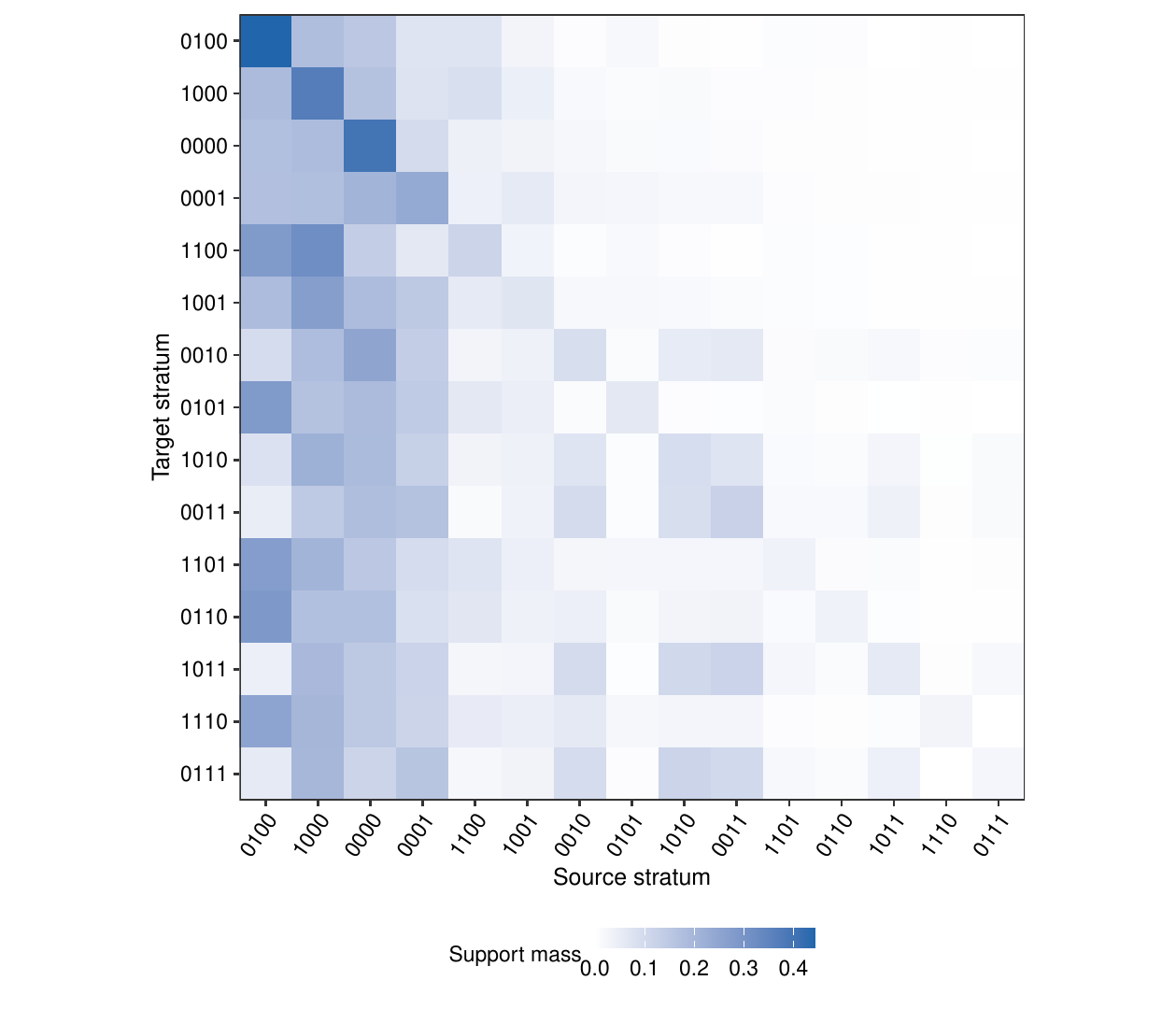}
\caption{Posterior mean allocation-based LCM support matrix. Rows represent target strata and columns represent source strata. The four-digit labels denote respiratory, cardiovascular, hematologic, and sepsis indicators, in that order.}
\label{fig:supp_rhc15_heatmap}
\end{figure}

\paragraph{LCM support diagnostics.}
Figures~\ref{fig:supp_rhc15_external} and~\ref{fig:supp_rhc15_heatmap} show greater external support in smaller strata and its attribution across source strata. The maximum posterior mean mass on unoccupied components was 0.0033, accounting for small support-matrix row-sum deficits.

\end{document}